\documentclass[prx,twocolumn,superscriptaddress,nofootinbib,longbibliography,floatfix]{revtex4-2}
\usepackage{amsmath,amssymb}
\usepackage{graphicx}

\usepackage{lmodern}

\usepackage{booktabs}
\usepackage{xcolor}
\usepackage{braket}
\usepackage{adjustbox}
\usepackage[colorlinks=true,linkcolor=blue,citecolor=blue,urlcolor=blue]{hyperref}
\graphicspath{{figures/}}

\newcommand{\Nt}{\tilde{N}}
\newcommand{\Neff}{N_{\mathrm{eff}}}
\newcommand{\lmax}{\lambda_{\max}}
\newcommand{\rhoM}{\rho(W_M)}
\newcommand{\hN}{h_N}
\newcommand{\Shat}{\hat{S}}
\newcommand{\Wout}{W_{\mathrm{out}}}
\newcommand{\Ttrain}{T_{\mathrm{train}}}
\newcommand{\VPT}{\mathrm{VPT}}
\newcommand{\e}[1]{\times 10^{#1}}
\newcommand{\EV}{\mbox{EV}}
\newcommand{\DFT}[1]{\mbox{DFT@#1}}
\newcommand{\DFTth}{\mbox{DFT$_{\mathrm{th}}$}}
\newcommand{\DFTclosed}{\mbox{DFT$_{\mathrm{closed}}$}}
\newcommand{\DFTsign}[1]{\mbox{DFT$_{\mathrm{sign}}$@#1}}
\newcommand{\DFTthsign}{\mbox{DFT$_{\mathrm{th,sign}}$}}
\newcommand{\DFTtwo}[1]{\mbox{DFT2@#1}}
\newcommand{\EVsamp}[1]{\mbox{EV$_{\mathrm{samp}}$@#1}}
\newcommand{\classarm}{input-driven}
\newcommand{\qdrive}{QPU-driven}
\newcommand{\randarm}{\mbox{rand}}
\newcommand{\msub}[1]{\texttt{#1}}
\newcommand{\SM}{Supplemental Material}

\newcommand{\fresnel}{\texttt{FRESNEL\_CAN1}}

\renewcommand{\EV}{\mbox{EV-QRC}}
\renewcommand{\DFT}[1]{\mbox{DFT-QRC@#1}}
\newcommand{\DFTQRC}{\mbox{DFT-QRC}}

\newcommand{\SMsweeps}{S1}          
\newcommand{\SMdoublescroll}{S3}    
\newcommand{\SMsurrogate}{S5}       
\newcommand{\SMstatistics}{S6}      
\newcommand{\SMimplementation}{S7}  
\newcommand{\SMclosedform}{S9}      
\newcommand{\SMversions}{S10}       
\newcommand{\SMdftderivation}{S11}  

\begin{document}

\title{Measurement-efficient hybrid quantum-classical reservoir computing on a Rydberg processor}

\author{Filip Wudarski}
\affiliation{USRA Research Institute for Advanced Computer Science (RIACS), CA}
\author{Lorenzo Moro }
\affiliation{Pasqal SaS, France}
\author{Evan Philip }
\affiliation{Pasqal SaS, France}
\author{Shaheen Acheche}
\affiliation{Pasqal SaS, France}
\author{Antonio Sannia}
\affiliation{USRA Research Institute for Advanced Computer Science (RIACS), CA}
\author{Roberta Zambrini}
\affiliation{Institute for Cross-Disciplinary Physics and Complex Systems (IFISC), Spain}
\author{Antonio A. Gentile}
\affiliation{Pasqal SaS, France}

\author{Davide Venturelli}
\affiliation{USRA Research Institute for Advanced Computer Science (RIACS), CA}

\date{\today}

\begin{abstract}
Quantum reservoir computers are often defined by quantum dynamics producing exact expectation values of observables, although estimating these on hardware requires many repeated measurements.
This sampling cost is critical in autonomous forecasting, where measurement errors propagate through the feedback loop.
We study how the feature map sets the sampling requirement in a hybrid reservoir that couples a globally driven neutral-atom register to classical recurrent memory.
On a standard benchmark for forecasting chaotic dynamics, the conventional expectation-value feature map (\EV) is highly sensitive to finite-sampling noise.
We propose a discrete-Fourier-transform feature map (\DFTQRC), which builds nonlinear features directly from the measurement record and is approximately a function of single-atom outcome probabilities.
In emulation, we uncover a trade-off between forecast horizon and measurement cost: exact \EV\ gives the longest forecasts, but matching it by sampling is prohibitively expensive even for the shallowest circuit; \DFTQRC\ forecasts less far but needs only tens to a thousand shots per time step.
We demonstrate its feasibility on Pasqal's Fresnel processor, running both training and autonomous prediction with eight-atom registers multiplexed on a 48-atom array.
The map from measurement record to features is therefore a design parameter of quantum reservoir computing, to be chosen jointly with the input encoding to suit the available measurement budget.
\end{abstract}

\maketitle

\section{Introduction}\label{sec:intro}

Reservoir computing uses a fixed dynamical system to encode an input history and trains a linear read-out to perform the desired task~\cite{jaeger2001echo,maass2002realtime,jaeger2004harnessing,lukosevicius2009reservoir}.
Echo-state networks based on this principle can forecast chaotic dynamics over several Lyapunov times~\cite{pathak2018model,vlachas2020backpropagation}.
The reservoir may be implemented in a physical system; quantum reservoir computing (QRC) uses quantum dynamics for this purpose~\cite{fujii2017harnessing,mujal2021opportunities,martinezpena2021dynamical, Sannia2024}, including for forecasting chaotic signals~\cite{ahmed2025optimal,sharifian2026chaotic}.
Implementations and proposals span superconducting processors~\cite{chen2020temporal,suzuki2022natural,connerty2026pde}, photonic platforms~\cite{spagnolo2022memristor,suprano2024qelm,paparelle2025memory,wang2026photonic} and analog arrays of neutral atoms excited to Rydberg states~\cite{browaeys2020manybody,henriet2020quantum,bravo2022rydberg,kornjaca2024large,nigro2026neutralatom}; measured neutral-atom dynamics have also served as fixed feature maps for classical learning beyond time series~\cite{garrigues2026graph}.
In hybrid quantum-classical architectures, measurement outcomes are processed classically at each time step and can be incorporated into a feedback loop~\cite{pfeffer2022hybrid,pfeffer2023reduced,wudarski2023hybrid,gyurik2026feature,tandon2025corrosion,collcomas2026hybrid,paparelle2025memory, KobayashiFeed, jknv-3tx7, sannia2026temporal}.
Classical recurrent dynamics can also retain the input history when the quantum register is measured and reinitialized~\cite{settino2024memory}.

\begin{figure*}[t]

\includegraphics[width=\textwidth]{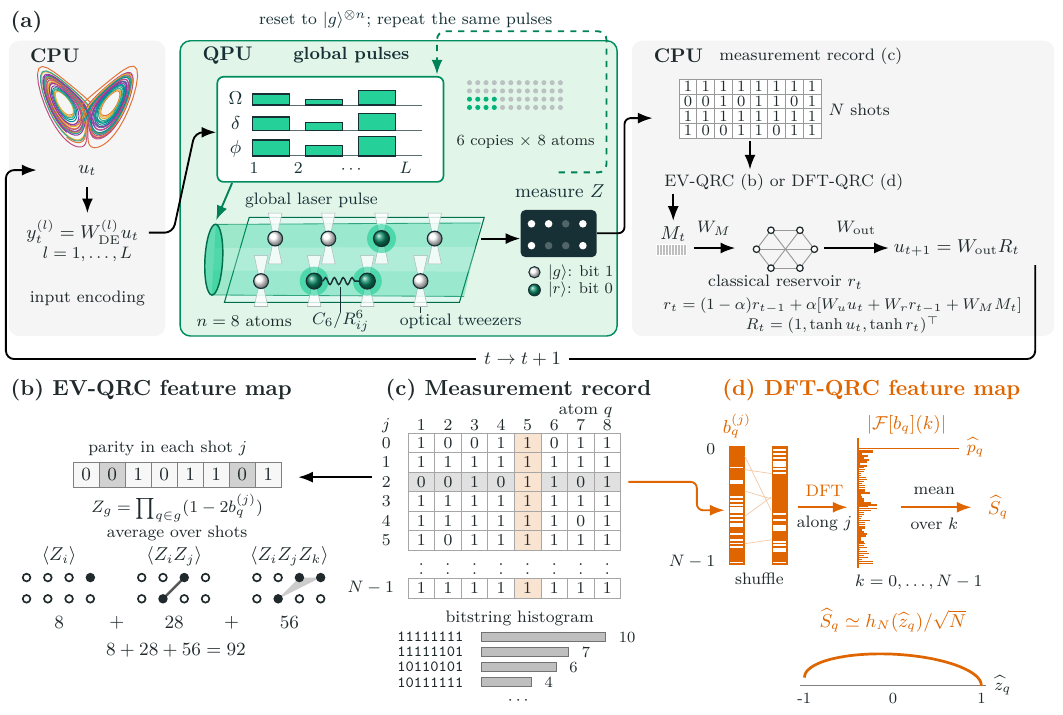}
\caption{The hybrid quantum-classical reservoir computer and its two feature maps.
(a) One time step. The CPU encodes the input $u_t$ into $L$ global laser pulses with parameters $(\Omega,\delta,\phi)$, $y^{(l)}_t = W^{(l)}_{\mathrm{DE}} u_t$.
The QPU drives $n=8$ atoms, starting in $\ket{g}$, and measures them in the $Z$ basis ($1$: $\ket{g}$, $0$: $\ket{r}$); $N$ repetitions form the measurement record (on hardware, six register copies give six shots per repetition).
The CPU maps the record to the $92$-entry vector $M_t$, updates the classical reservoir $r_t$ and feeds the prediction $\Wout R_t$ back as the next input.
(b) \EV\ feature map: shot-averaged parities of the $8$ single atoms, $28$ pairs and $56$ triples (grey: one triple in one shot).
(c) Measurement record, with bit $b_q^{(j)}$ for shot $j$ and atom $q$, and its bitstring histogram.
(d) \DFTQRC\ feature map: the column of one atom (orange) is randomly reordered and Fourier transformed along the shot index (not physical time). The mean spectral magnitude over $R$ orderings gives $\Shat_q \approx \hN(\hat z_q)/\sqrt N$, a nonlinear function of the sampled magnetization $\hat z_q$ (curve). The bit data are illustrative.}
\label{fig:pipeline}
\end{figure*}

The measurement feature map introduces a distinction between idealized performance and experimental cost.
Many QRC studies use expectation-value features of selected observables evaluated exactly in noiseless simulation~\cite{wudarski2023hybrid,pfeffer2023reduced,gyurik2026feature}, or use sufficiently many measurements that further sampling no longer changes the reported performance~\cite{pfeffer2022hybrid}.
On a processor, each preparation--evolution--measurement cycle, or shot, returns a bitstring and collapses the quantum state of the register.
Expectation values must then be estimated from repeated shots, with a statistical error that decreases as $N^{-1/2}$ for $N$ independent repetitions.
The required measurement precision therefore has a direct resource cost.

Finite sampling is known to degrade the performance of reservoirs evaluated with exact expectation values~\cite{wudarski2023hybrid,pfeffer2023reduced}, and several studies have examined the shot requirements of quantum reservoirs and extreme learning machines~\cite{khurana2026shots,lomonaco2026shotnoise,lomonaco2026triple}.
Proposed responses include selecting resolvable output functions, modifying the measurement scheme, processing sampled features, making fuller use of the measurement statistics, training with very few shots per input and designing memory mechanisms that tolerate measurement noise~\cite{hu2023eigentasks,khan2021finitely,mujal2023timeseries,liu2026practical,ahmed2025optimal,baumann2026reorganizing,wang2026fisher,hahto2025statistics,romancino2026singleshot}.
These approaches motivate treating measurement resources as part of the reservoir design rather than as a separate implementation detail.

Sampling errors are especially consequential in autonomous forecasting.
After training, the prediction at one time step becomes the input at the next, without correction from the true trajectory.
Measurement fluctuations therefore perturb the recurrent dynamics, and the sensitivity of a chaotic target can amplify their effect on subsequent predictions.

Here we investigate how the feature map applied to a finite measurement record affects autonomous forecasting.
The record is a table with one row per shot and one column per atom [Fig.~\ref{fig:pipeline}(c)].
The conventional expectation-value (EV) feature map averages products of measurement outcomes [Fig.~\ref{fig:pipeline}(b)]; we call the reservoir computer that uses it \EV.
The proposed discrete-Fourier-transform (DFT) feature map applies a Fourier transform along the shot index of each atom's outcomes and averages the magnitudes of its Fourier components [Fig.~\ref{fig:pipeline}(d)]; we call the resulting reservoir computer \DFTQRC.
The shots are independent repetitions, so this construction does not resolve a physical temporal spectrum.
After averaging over random shot orderings, it defines a nonlinear feature of each atom's empirical outcome probability.
Its role is to provide useful finite-sample features to the classical reservoir.

We compare the two methods in a hybrid architecture in which each input controls global laser pulses on a neutral-atom register, $Z$-basis measurements supply the features, and a leaky classical reservoir retains the input history~\cite{gyurik2026feature}.
On the Lorenz-63 system~\cite{lorenz1963deterministic}, a standard benchmark for chaotic forecasting~\cite{ahmed2025optimal,wang2026kernels}, we find that forecast performance depends strongly on both the feature map and the input encoding.
In the shallow configuration studied, a Gaussian model of sampling noise predicts that \EV\ requires a nominal budget of order $10^{10}$ shots per time step to recover the forecast horizon obtained with exact expectation values. 
\DFTQRC\ reaches comparable horizons with 60 sampled shots, within the statistical uncertainty of the comparison. The comparison with exact \EV\ at its best encoding amplitude depends on both shot count and depth.

We also conduct the full protocol, training and autonomous forecasting, on Pasqal's Fresnel processor, multiplexing six copies of the eight-atom register on a 48-atom array to supply this measurement budget; the experiment demonstrates that the protocol is feasible on current hardware.
Sections~\ref{sec:methods} and~\ref{sec:results} present the architecture and the numerical and experimental comparisons, respectively.
Section~\ref{sec:discussion} discusses why sampling-efficient forecasting requires a joint choice of feature map and operating regime.

\section{The hybrid reservoir computer}\label{sec:methods}

\subsection{One time step at a glance}\label{sec:m-overview}

Figure~\ref{fig:pipeline}(a) summarizes one time step of the hybrid reservoir computer.
The architecture extends an echo-state network~\cite{jaeger2001echo,jaeger2004harnessing,lukosevicius2009reservoir} with an input channel supplied by a quantum processor, 
following the neutral-atom workflow of Ref.~\cite{gyurik2026feature}, which will be reviewed below.

A classical computer (CPU) converts the current input into the parameters of global laser pulses.
The quantum processor (QPU) prepares the atom register, applies the pulses and measures each atom.
Repeating this cycle $N$ times produces the measurement record.
The CPU maps the record to a feature vector and supplies it, together with the input, to a leaky classical reservoir.
A linear read-out predicts the next input and is the only trained component.
The quantum register is reinitialized before every shot, so memory of earlier inputs resides entirely in the classical reservoir.

\subsection{Forecasting task}\label{sec:m-task}

We forecast the Lorenz-63 system~\cite{lorenz1963deterministic},
\begin{equation}
\dot x = \sigma (y - x),\quad \dot y = x(\rho - z) - y,\quad \dot z = xy - \beta z,
\label{eq:lorenz}
\end{equation}
with $\sigma = 10$, $\rho = 28$ and $\beta = 2.667$, integrated with the step $dt = 0.01$ along a single trajectory that starts from $(x_0, y_0, z_0) = (17.6772,\, 12.9314,\, 43.9140)$.
We report this starting point for reproducibility; it has no special role, and we do not expect the conclusions to depend on it [the hyperparameter sweeps in the \SM\ (SM), Sec.~\SMsweeps, use ten initial conditions].
The largest Lyapunov exponent of the system is $\lmax = 0.906$, so that one Lyapunov time, the time over which a small error grows by a factor $e$, is $1.104$ time units, or $110$ steps.
The reservoir computer is trained on the first $\Ttrain = 1530$ steps of the trajectory ($13.9$ Lyapunov times), of which the first $150$ serve as a warm-up and are left out of the fit, and it then forecasts the continuation.
A second benchmark, the double-scroll circuit, is reported in SM Sec.~\SMdoublescroll.

The input $u_t \in \mathbb R^{d_u}$, with $d_u = 3$, is the state $d_t = (x, y, z)$ at step $t$, rescaled in two steps.
We divide it by the largest absolute value across all components and time steps in the training window, then multiply the result by a dimensionless factor $s$,
\begin{equation}
u_t = s\, \frac{d_t}{\max_{i,\,t' \le \Ttrain} |d_i(t')|}.
\label{eq:norm}
\end{equation}
The encoding amplitude $s$ controls the magnitude of the input supplied to the pulse-encoding map.

\subsection{Neutral-atom register}\label{sec:m-quantum}

The quantum processor is an array of neutral atoms held in optical tweezers~\cite{browaeys2020manybody,henriet2020quantum}.
For our main analysis we use a register of $n = 8$ atoms, a $4\times2$ block of a square lattice with a nominal spacing of $6\,\mu$m [Fig.~\ref{fig:pipeline}(a)], in which every site carries a small fixed random displacement that breaks the symmetries of the lattice (SM Sec.~\SMimplementation).
The atomic positions remain fixed throughout each run; the input is encoded in the laser controls.
Each atom is a two-level system, with ground state $\ket{g}$ and Rydberg state $\ket{r}$, and all atoms are driven together by a laser pulse of Rabi frequency $\Omega$, detuning $\delta$ and phase $\phi$,
\begin{equation}
H/\hbar = \sum_i \Big[\frac{\Omega}{2}\big(e^{-i\phi}\ket{g}\!\bra{r}_i + \mathrm{h.c.}\big)
- \delta\, n_i\Big] + \sum_{i<j} \frac{C_6}{R_{ij}^6} n_i n_j,
\label{eq:ham}
\end{equation}
where $n_i = \ket{r}\!\bra{r}_i$ and $R_{ij}$ is the distance between atoms $i$ and $j$.
The last term is the van der Waals interaction between atoms in the Rydberg state.
At the nearest-neighbor separation, this interaction exceeds the maximum drive by an order of magnitude in the emulated device (SM Sec.~\SMimplementation), placing the register in a strongly interacting regime.
The drive is global: $\Omega$, $\delta$ and $\phi$ are the same for every atom.
We implement the protocol on Pasqal's Fresnel processor, which provides these global controls (Sec.~\ref{sec:r-qpu}).

\subsection{From the input to the measurement record}\label{sec:m-algorithm}

\paragraph{Data encoding (CPU).}
The input is encoded in a sequence of $L$ global laser pulses.
Each pulse defines one layer, and we vary the depth from $L=1$ to $5$.
For layer $l$ the normalized input of Eq.~\eqref{eq:norm} is mapped to three scalars,
\begin{equation}
y^{(l)}_{t} = W^{(l)}_{\mathrm{DE}} u_t = (y_\Omega^{(l)}, y_\delta^{(l)}, y_\phi^{(l)}),
\label{eq:encode}
\end{equation}
by a $3\times3$ matrix $W^{(l)}_{\mathrm{DE}}$, built from three $1\times3$ rows, one per pulse parameter, whose entries are drawn uniformly from $[-1, 1]$ and rescaled to a largest singular value of $0.9$.
The encoding matrices are drawn independently for each layer and remain fixed throughout each run.
The three scalars set the pulse of layer $l$,
\begin{equation}
\begin{aligned}
\Omega^{(l)} &= P_\Omega \min(|y_\Omega^{(l)}| + \Omega_0, 1),\\
\delta^{(l)} &= P_\delta\,\mathrm{clip}(y_\delta^{(l)},-1,1),\qquad \phi = y_\phi^{(l)},
\end{aligned}
\label{eq:fde}
\end{equation}
with $P_\Omega = P_\delta = 10$ rad/$\mu$s and dimensionless offset $\Omega_0=0.5655$, corresponding to a minimum Rabi frequency $P_\Omega\Omega_0$ (SM Sec.~\SMimplementation).
The offset maintains a nonzero drive at small inputs, while clipping bounds the Rabi frequency and detuning.
Before clipping, the input-dependent pulse modulation scales with $s$.
Changing $s$ therefore changes the quantum encoding, rather than merely rescaling the classical read-out.
Each pulse is constant and lasts $1000$ ns. During the $16$ ns between consecutive layers, the drive is off and the interaction remains active.
For a single pulse, its absolute phase does not affect the $Z$-basis statistics of this initial state.
For multiple pulses, a common phase shift remains irrelevant, but relative phases between layers can affect the measurement probabilities.
The sequences are built with Pulser~\cite{silverio2022pulser}.

\paragraph{Quantum evolution and measurement (QPU).}
For every shot the register starts with all atoms in $\ket{g}$.
The $L$ pulses $U[y^{(1)}_t],\dots,U[y^{(L)}_t]$ generated by Eq.~\eqref{eq:ham} are applied in sequence, and every atom is then measured in the $Z$ basis, which tells whether it is found in $\ket{g}$ or in $\ket{r}$.
Each shot therefore returns one bit per atom.
We write $b_q^{(j)} \in \{0,1\}$ for the bit of atom $q$ in shot $j$, with $b = 1$ for an atom found in $\ket{g}$, so that the initial state reads $1$ on every atom.
At each time step, the sequence is repeated $N$ times with identical controls.
The resulting bitstrings form the $N\times n$ table shown in Fig.~\ref{fig:pipeline}(c). The processor returns this record as a histogram of the observed bitstrings.
The classical processor receives this measurement record as the output of the quantum calculation at step $t$.
Because the register is prepared afresh at every step, the quantum layer is a memoryless function of $u_t$, and its depth does not grow with $t$.

Each column of the record samples the marginal probability $p_q$ that atom $q$ returns the outcome $1$.
We express it through the magnetization $z_q \equiv \langle Z_q\rangle = 1 - 2p_q$, which equals $-1$ in the initial state.
Its sampled value is $\hat z_q = 1 - 2\hat p_q$, where $\hat p_q$ is the fraction of the $N$ shots in which the bit is $1$.

\subsection{From the record to features: two feature maps}\label{sec:m-readout}

The feature map takes the measurement record [Fig.~\ref{fig:pipeline}(c)] to a feature vector $M_t\in\mathbb R^{d_M}$.
We compare the feature maps used in \EV\ and \DFTQRC\ [Fig.~\ref{fig:pipeline}(b,d)].
Both produce vectors of the same dimension, allowing them to drive the same classical architecture.

\vspace{0.6\baselineskip}
\paragraph{Expectation-value feature map (EV-QRC).}
This feature map represents the standard in the literature~\cite{wudarski2023hybrid,gyurik2026feature,kornjaca2024large,tandon2025corrosion}: it summarizes the record by expectation values.
For each group $g$ of one, two or three atoms, define the Pauli-$Z$ string $Z_g=\prod_{q\in g}Z_q$.
With the convention of Sec.~\ref{sec:m-algorithm} a bit $1$ means $Z_q = -1$, so in a single shot $Z_g$ equals $+1$ if the bits of the group contain an even number of ones and $-1$ if they contain an odd number.
Its expectation value $\langle Z_g\rangle$ is the average of this $\pm1$ value over infinitely many shots.
The EV feature map collects the expectation values of all such strings,
\begin{equation}
\begin{aligned}
M_t &= \big(\langle Z_i\rangle,\ \langle Z_i Z_j\rangle,\ \langle Z_i Z_j Z_k\rangle\big)^{\!\top},\\
d_M &= n + \binom{n}{2} + \binom{n}{3}\ ,
\end{aligned}
\label{eq:ev}
\end{equation}
that is, $8$ single atoms, $28$ pairs and $56$ triples for $n = 8$, hence $d_M = 92$ features [Fig.~\ref{fig:pipeline}(b)].
All of them are diagonal in the measurement basis, so one record serves the $92$ strings at once: from $N$ shots, $\langle Z_g\rangle$ is estimated as $(N_0 - N_1)/N$, where $N_0$ ($N_1$) counts the rows of the record in which the bits of the group have even (odd) parity.

This estimate fluctuates from one record to the next. For any such string, denoted by $P$ hereafter, the standard deviation is
\begin{equation}
\mathrm{std}(\widehat{\langle P\rangle}) = \sqrt{(1 - \langle P\rangle^2)/N},
\label{eq:shotnoise}
\end{equation}
independently of the number of atoms in the string.
Reducing this statistical uncertainty by a factor of ten requires a hundredfold increase in the shot count.
In emulation, \EV\ can be evaluated in its exact form: the expectation values are computed from the final state of the emulated register, as if $N \to \infty$, which is how hybrid reservoirs are commonly assessed~\cite{wudarski2023hybrid,pfeffer2023reduced,gyurik2026feature}.
Its evaluation at a finite number of shots is described in Sec.~\ref{sec:m-metrics}.

\vspace{0.6\baselineskip}
\paragraph{Discrete-Fourier-transform feature map (DFT-QRC).}
The DFT feature map constructs one feature per atom from its column of outcomes [Fig.~\ref{fig:pipeline}(d)].
For atom $q$, the column contains $b_q^{(0)},\ldots,b_q^{(N-1)}$.
The independent shots have no physically meaningful temporal ordering, and the processor returns their histogram [Fig.~\ref{fig:pipeline}(c)].
We reconstruct a randomly ordered record, apply a discrete Fourier transform along its shot index, and average the magnitudes of all Fourier components, including the zero-frequency component:

\begin{equation}
\begin{aligned}
\mathcal F[b_q](k) &= \frac{1}{N}\sum_{j=0}^{N-1} b_q^{(j)} e^{2\pi i jk/N},\\
\Shat_q &= \frac{1}{N}\sum_{k=0}^{N-1} \big|\mathcal F[b_q](k)\big| .
\end{aligned}
\label{eq:dft}
\end{equation}
Here $k=0,\ldots,N-1$ labels Fourier bins and is conjugate to the shot index $j$; it does not represent a physical temporal frequency.
We average $\Shat_q$ over $R=1000$ random orderings to reduce the variability introduced by shuffling.
To give the measurement vector the same dimension as in the EV feature map, the entry assigned to a pair or a triple $g$ is the mean of the features of its atoms,
\begin{equation}
\hat O_g = \frac{1}{|g|}\sum_{q\in g} \Shat_q .
\label{eq:dft-edge}
\end{equation}
The resulting vector has $d_M=92$ components but only $n=8$ constituent features.
The pair and triple entries are linear combinations of these features, rather than estimates of multi-atom correlators.

Averaging over all orderings makes the feature an exact function of the empirical single-atom probability $\hat p_q$.
This function is well approximated by a nonlinear map of $\hat z_q=1-2\hat p_q$.
For independent Bernoulli outcomes with $p_q=(1-z_q)/2$, its expectation over measurement records satisfies
\begin{equation}
\mathbb E\,\Shat_q \simeq \frac{\hN(z_q)}{\sqrt N},\qquad
\hN(z) = \frac{\sqrt\pi}{4}\sqrt{1-z^2} + \frac{1-z}{2\sqrt N},
\label{eq:closedform}
\end{equation}
The leading term depends on the outcome variance $p_q(1-p_q)$; the second term is the zero-frequency contribution.
Thus the DFT construction emphasizes marginal outcome fluctuations, with a characteristic scale $N^{-1/2}$, rather than reconstructing the EV vector.
The corresponding approximation for a fixed record is $\Shat_q\simeq\hN(\hat z_q)/\sqrt N$ after averaging over orderings (derivation: SM Sec.~\SMdftderivation; numerical checks: SM Sec.~\SMclosedform).

\subsection{Classical reservoir, training and autonomous forecasting}\label{sec:m-reservoir}

The measurement vector $M_t$ and the current input jointly drive the classical reservoir $r_t\in\mathbb R^{d_r}$,
\begin{equation}
r_t = (1-\alpha)\, r_{t-1} + \alpha\big[W_u u_t + W_r r_{t-1} + W_M M_t\big],
\label{eq:reservoir}
\end{equation}
where the leak rate $\alpha$ controls the fraction of the state updated at each step.
The fixed random matrices $W_u\in\mathbb R^{d_r\times d_u}$, $W_r\in\mathbb R^{d_r\times d_r}$ and $W_M\in\mathbb R^{d_r\times d_M}$ are generated as for $W_{\mathrm{DE}}^{(l)}$: 
uniform random entries rescaled to prescribed largest singular values.
The prescribed value is $0.9$ for $W_u$ and $W_r$; the value for $W_M$ is specified below.
This linear recurrence retains the input history.Reference~\cite{baumann2026elm} shows that a quantum layer that is reset at every step can reproduce a quantum reservoir with memory if and only if the influence of the inputs it no longer receives fades; what then limits accuracy is the feature map and the precision of the measurements. In that analysis the history enters through a finite window of recent inputs, whereas here the classical recurrence of Eq.~\eqref{eq:reservoir} carries it.
Nonlinearity enters through the quantum feature map $u_t\mapsto M_t$ and through the composite vector,
\begin{equation}
R_t = \big(1,\ \tanh u_t,\ \tanh r_t\big)^{\!\top} \in \mathbb R^{d_s},
\label{eq:state}
\end{equation}
where the hyperbolic tangent acts elementwise, as in our earlier hybrid reservoir computers~\cite{wudarski2023hybrid,gyurik2026feature}.
The shapes of these matrices follow from three dimensions: $d_u=3$ for the input, $d_M=92$ for the measurement vector and $d_r$ for the state of the classical reservoir.
We set $d_r=d_M=92$, so that the composite vector has $d_s=1+d_u+d_r=96$ components and $\Wout$ is a $d_u\times d_s = 3\times96$ matrix.
Both feature maps use the same matrix $W_M$, with largest singular value $\rho(W_M)=15$, and neither measurement vector is standardized.
Consequently, the $O(N^{-1/2})$ DFT features and the $O(1)$ EV features drive the reservoir at different scales (SM Sec.~\SMsweeps).

The prediction of the next input is $\Wout R_t$. Only $\Wout$ is trained. Ridge regression~\cite{hoerl1970ridge} yields $\Wout$ in closed form without iterative optimization,
\begin{equation}
\Wout = \mathbf{U}\mathbf{R}^T\left(\mathbf{R}\mathbf{R}^T +\eta \mathbb{I}\right)^{-1},
\label{eq:ridge}
\end{equation}
where the columns of $\mathbf R$ contain the composite vectors after the warm-up interval, those of $\mathbf U$ contain the corresponding targets $u_{t+1}$, and $\eta$ is the regularization strength.
The model therefore predicts the next normalized input directly.

During training, the true trajectory supplies the input at every step.
During autonomous forecasting, the prediction $\Wout R_t$ supplies the next input, and the complete encoding, quantum measurement and classical update cycle is repeated [Fig.~\ref{fig:pipeline}(a)].
No subsequent observation of the target system corrects the forecast.
Sampling fluctuations and model errors therefore propagate through the feedback loop.

\subsection{Model variants and performance metrics}\label{sec:m-metrics}

\paragraph{Model variants.}
We compare exact \EV\ with \DFTQRC\ at $N=60$, $100$ or $1000$ sampled shots, denoted \DFT{$N$}. For \EV, generating records of up to $10^{12}$ shots per time step is prohibitive. In the simulator, we therefore model the sampling error in Eq.~\eqref{eq:shotnoise} by adding independent Gaussian perturbations with a common standard deviation $\sigma$ to the exact features. We clip the resulting values to $[-1,1]$ and label each noise level by the nominal shot count $\Nt=\sigma^{-2}$.
We describe and calibrate this finite-shot approximation in SM Sec.~\SMsurrogate. The \classarm\ control sets $W_M=0$, so that only the classical input drives the reservoir; it remains nonlinear in the input history through Eq.~\eqref{eq:state}.
The \qdrive\ control sets $W_u=0$, so that the reservoir receives the input only through the quantum features, while the direct term $\tanh u_t$ remains in the composite vector.
Most variants are evaluated for $L=1$ to $5$ pulse layers and several encoding amplitudes $s$.
SM Sec.~\SMversions\ lists the configurations and shared hyperparameters. 
The leak rate $\alpha$, the scale $\rho(W_M)$ of the measurement matrix and the training length $\Ttrain$ were selected from sweeps of the single-layer exact \EV\ at a small encoding amplitude (SM Sec.~\SMsweeps); the regularization $\eta$, the other matrix scales and the warm-up were fixed before these sweeps, and the pulse bounds $P_\Omega$ and $P_\delta$ were set independently of either feature map.
\DFTQRC\ uses the same values without retuning: only the encoding amplitude $s$ and the depth $L$, which are scanned for both methods (Sec.~\ref{sec:r-dft}; SM Sec.~\SMstatistics), differ between the operating points compared.

\paragraph{Valid prediction time.}
Chaotic dynamics amplify small perturbations, limiting the duration of accurate autonomous forecasts.
We quantify this duration by the valid prediction time (VPT)~\cite{pathak2018model,vlachas2020backpropagation}: the first time at which the normalized prediction error exceeds a prescribed threshold.
For the true trajectory $d(t)$ and forecast $\tilde d(t)$,
\begin{equation}
\begin{aligned}
a(t) &= \sqrt{\frac{1}{d_u}\sum_i \Big(\frac{d_i(t) - \tilde{d}_i(t)}{\varsigma_i}\Big)^2},\\
\VPT &= dt \cdot \min\{t : a(t) > \theta\},\qquad \theta = 0.3,
\end{aligned}
\label{eq:vpt}
\end{equation}
where $\varsigma_i$ is the standard deviation of component $i$ of the true trajectory over the evaluated segment.
We express VPT in Lyapunov times, $\lambda_{\max}\,\mathrm{VPT}$.
Forecasts that remain below the threshold at the end of the nominal 300-step horizon are extended to the first crossing (SM Sec.~\SMimplementation).

\paragraph{Randomization seeds.}
Each seed specifies the random matrices $W_{\mathrm{DE}}^{(l)}$, $W_u$, $W_r$ and $W_M$, together with the pseudorandom sampling sequence, defining one reservoir instance.
The numerical comparisons use the same 20 seeds and the same Lorenz trajectory.
When we pair instances for VPT comparisons, the two models use the same seed and therefore the same random matrices; the comparison thereby accounts for the substantial variation across seeds.

\paragraph{Paired comparison.}
Because VPT spans approximately two orders of magnitude, we compare model A with model B through the ratio of their VPTs on the same seed $j$, $\VPT^{\mathrm{A}}_j/\VPT^{\mathrm{B}}_j$. We summarize the 20 seeds by the median of the logarithm of this ratio and convert it back into a ratio, which we call the fold change,
\begin{equation}
\begin{aligned}
\Delta_j &= \log_{10}\VPT^{\mathrm{A}}_j - \log_{10}\VPT^{\mathrm{B}}_j,\\
\mathrm{fold} &= 10^{\mathrm{median}_j \Delta_j},
\end{aligned}
\label{eq:fold}
\end{equation}
of model A relative to model B: a fold change of $2$ means that model A typically forecasts twice as far as model B on the same reservoir instance, and a fold change of $0.5$ half as far.
We report its $95\%$ confidence interval and the number of seeds on which model A forecasts longer.
A fold change of one indicates equal forecast horizons. We consider a difference resolved only when the entire interval lies either above or below one (procedure and conventions: SM Sec.~\SMstatistics).

\section{Results}\label{sec:results}

Figure~\ref{fig:shot} summarizes the emulation results.
Both methods forecast the Lorenz trajectory in closed loop over a few Lyapunov times [Fig.~\ref{fig:shot}(a)], but at very different measurement costs [Fig.~\ref{fig:shot}(b)].
They perform well in opposite ranges of the encoding amplitude [Fig.~\ref{fig:shot}(c)].
The horizon of exact \EV\ grows over the first three pulse layers; increasing the shot count raises the estimated depth at which \DFTQRC\ matches it (Sec.~\ref{sec:r-dft}).
Sections~\ref{sec:r-shot} and~\ref{sec:r-dft} discuss the three panels in this order; Sec.~\ref{sec:r-qpu} reports the hardware run.

\subsection{Shot requirements of EV-QRC}\label{sec:r-shot}

\begin{figure*}[t]
\includegraphics{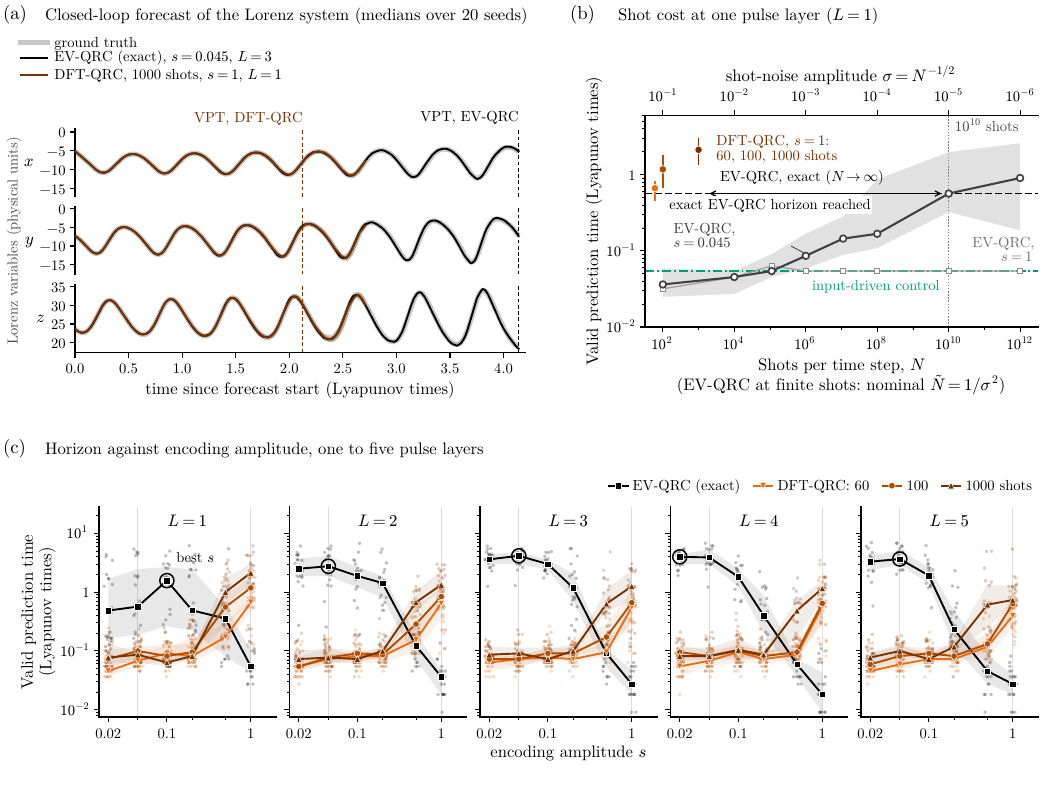}

\caption{Emulation results for \EV\ and \DFTQRC: forecasts, shot cost and encoding regimes.
(a) Closed-loop forecast of the Lorenz coordinates $x$, $y$ and $z$ (physical units; all three axes span the same range).
Grey: true trajectory.
Lines and shading: median and interquartile range over $20$ seeds for exact \EV\ ($s=0.045$, $L=3$) and \DFT{1000} ($s=1$, $L=1$).
Dashed vertical lines: median VPT, $4.14$ and $2.12$ Lyapunov times.
After $2.7$ Lyapunov times, the \EV\ median includes only seeds whose forecast is still valid ($11$ of $20$ at the end).
(b) Median VPT against the number of shots per time step, at $L=1$.
Open circles and band: \EV\ at $s=0.045$, with finite-shot noise approximated by Gaussian noise of standard deviation $\sigma$ (upper axis) and nominal shot count $\Nt=\sigma^{-2}$; median and interquartile range.
Dashed line: exact \EV\ at $s=0.045$.
Dash-dotted line: \classarm\ control, without quantum features.
Squares: \EV\ at $s=1$.
Filled circles and bars: \DFTQRC\ at $s=1$ with $60$, $100$ and $1000$ sampled shots.
Dotted vertical line: $10^{10}$ shots; double arrow: gap in shot number between \EV\ and \DFTQRC\ at the exact-\EV\ horizon.
At $s=1$, \EV\ remains at the control level for all shot counts.
(c) VPT as a function of the encoding amplitude $s$ for $L=1$ to $5$ pulse layers. The amplitude sets how strongly the data modulate the laser pulses.
Black squares: exact \EV; orange to brown: \DFTQRC\ with $60$, $100$ and $1000$ shots.
Lines and bands: median and interquartile range over $20$ seeds; faint points: individual seeds; vertical guides: $s=0.045$ and $s=1$.
Circles: best tested amplitude of exact \EV\ at each depth. \EV\ forecasts well only at small $s$, and \DFTQRC\ only at large $s$.}
\label{fig:shot}
\end{figure*}

The features of \EV\ are the expectation values of the measured observables.
We evaluate them exactly, which corresponds to the limit of infinitely many measurement shots per time step, and use exact \EV\ as the baseline for this subsection.
Exact \EV\ therefore defines the best performance attainable with this feature map. We ask how many shots are needed to recover it.

Figure~\ref{fig:shot}(a) shows this baseline at the best-performing configuration of exact \EV, $s=0.045$ and $L=3$, where its median VPT over 20 seeds is $4.14$ Lyapunov times.
For comparison, the panel also shows \DFTQRC, whose features are computed directly from a finite number $N$ of sampled shots and so need no infinite-shot idealization.
With $N=1000$, $s=1$ and $L=1$, its median VPT is $2.12$ Lyapunov times. Section~\ref{sec:r-dft} examines \DFTQRC\ in detail.

To assess how closely \EV\ approaches this baseline at a given shot budget, we vary the nominal shot count for a single pulse layer, $L=1$, at the same amplitude, $s=0.045$.
The exact \EV\ yields a median VPT of $0.566$ Lyapunov times [Fig.~\ref{fig:shot}(b), dashed line].

For $\Nt\lesssim10^6$, forecasting performance remains close to that of the \classarm\ control, in which quantum features are omitted [Fig.~\ref{fig:shot}(b), dash-dotted line].
The median VPT then increases over approximately four decades in shot count, approaching the exact reference at $\Nt\sim10^{10}$ (calibration of this estimate and its variation across seeds: SM Sec.~\SMsurrogate).

At $s=1$, \EV\ remains near the \classarm\ control at every shot number and in its exact form, where its median VPT is $0.054$ Lyapunov times.
Increasing the shot budget therefore does not remedy the poor performance of \EV\ at this amplitude.

\subsection{Low-shot forecasting: encoding amplitude and depth}\label{sec:r-dft}

At $L=1$ and $s=1$, \DFTQRC\ achieves median VPTs of $0.666$, $1.18$ and $2.12$ Lyapunov times with $N=60$, $100$ and $1000$ shots, respectively [Fig.~\ref{fig:shot}(b)].
These medians meet or exceed the exact \EV\ reference at $L=1$ and $s=0.045$. Under the Gaussian approximation, recovering this reference requires a nominal budget of order $10^{10}$ shots.
The paired folds relative to this reference [Eq.~\eqref{eq:fold}] are $0.72$, $1.18$ and $3.4$ for $N=60$, $100$ and $1000$, each with a $95\%$ confidence interval that includes one (SM Sec.~\SMstatistics).
These results support low-shot forecasting with \DFTQRC\ at horizons comparable to this reference in the shallow configuration, in the sense that none of the three paired differences is resolved.
The comparison uses different encoding amplitudes because the two methods perform best in distinct regimes [Fig.~\ref{fig:shot}(c)].

\EV\ performs well at $s\leq0.2$, with its best amplitude at or below $s=0.1$ for every depth, and deteriorates as we approach $s=1$.
\DFTQRC\ shows the opposite trend: performance remains low for $s\leq0.2$ and improves between $s=0.2$ and $0.5$, with fewer shots requiring a larger amplitude.
At $s=0.5$, \DFT{1000} reaches approximately one Lyapunov time for $L=1$, whereas \DFT{60} requires $s=1$.
We therefore evaluate each method in its favorable encoding regime.
The two methods also exhibit opposite trends with increasing depth.
The best tested amplitude of exact \EV\ shifts from $s=0.1$ with one pulse layer to $s=0.045$ with two and three [circles in Fig.~\ref{fig:shot}(c)], while the corresponding horizon grows from $1.57$ Lyapunov times to $2.75$ and $4.14$.
With four and five layers, the forecast horizon no longer increases ($3.98$ and $3.65$).
The horizon of \DFTQRC\ at $s=1$, in contrast, is shorter with five layers than with one for every shot number ($0.39$, $0.63$ and $0.73$ against $0.67$, $1.18$ and $2.12$ Lyapunov times for $60$, $100$ and $1000$ shots) [Fig.~\ref{fig:shot}(c)].

At greater depth, the comparison favors exact \EV.
For $L=2$ to $5$ at $s=0.045$, exact \EV\ outperforms the \DFTQRC\ variants by factors of approximately three to eight in all comparisons except \DFT{1000} at $L=2$, whose confidence interval reaches one (SM Sec.~\SMstatistics).
Apart from this exception, \DFTQRC\ wins on at most two of the 20 seeds.
At $L=2$, $3$ and $5$ this amplitude is also the best one for exact \EV.
Because the shot cost of \EV\ was measured only at $L=1$, the relative sampling requirements at greater depth remain undetermined.

\subsection{Hardware demonstration on the Fresnel processor}\label{sec:r-qpu}

\begin{figure*}[t]

\includegraphics{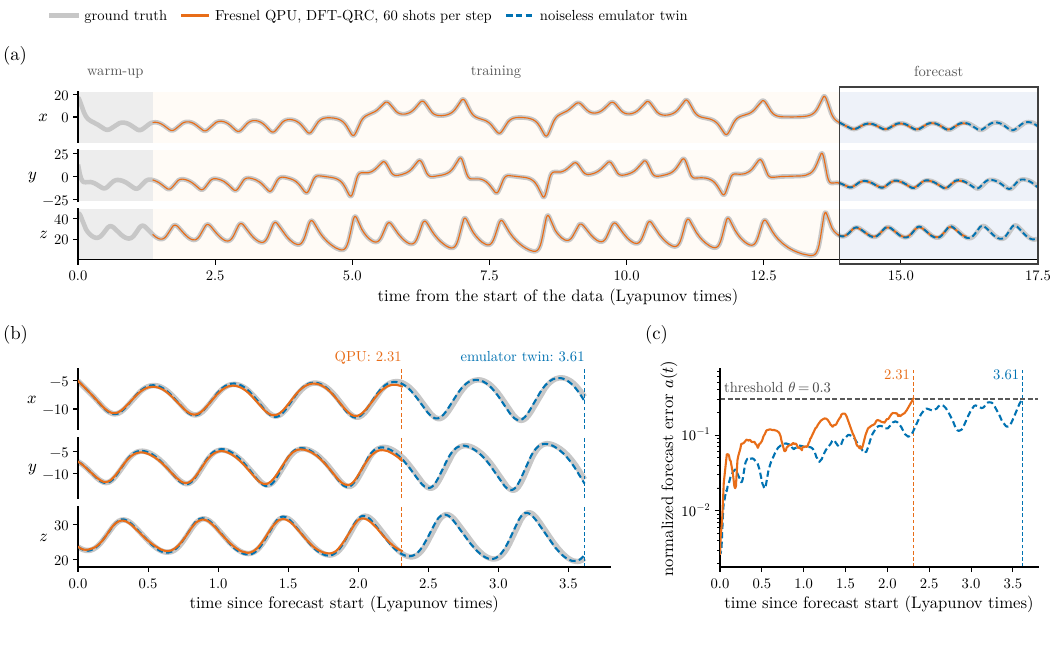}
\caption{\DFT{60} ($s=1$, $L=1$) run on the \fresnel\ QPU and on its emulator twin with the same setup.
(a) Lorenz coordinates $x$, $y$ and $z$ over the full run. Grey: true trajectory, which drives the QPU (orange) and the twin (blue, dashed) during warm-up (first $150$ steps) and training; box: forecast window, in which each run is driven by its own predictions.
(b) Forecast window enlarged; dashed vertical lines: VPT of each run.
(c) Normalized forecast error of each run [Eq.~\eqref{eq:vpt}], with the threshold $\theta=0.3$ that defines the VPT.}
\label{fig:hardware}
\end{figure*}

We implemented both training and autonomous forecasting on Pasqal's \fresnel\ processor, using \DFT{60} with $s=1$ and $L=1$. We selected the seed that performed best in the 20 emulations (SM Sec.~\SMimplementation).
Six copies of the eight-atom register were multiplexed on a 48-atom array and measured simultaneously.
Ten repetitions therefore supplied 60 logical shots per time step.
All 1530 warm-up and training steps, followed by the closed-loop forecast, were executed on hardware.

The Lorenz attractor has the shape of a butterfly, and the trajectory switches irregularly between its two wings. The training interval includes six such switches after warm-up [Fig.~\ref{fig:hardware}(a)].
The hardware forecast remains within the error threshold for $2.31$ Lyapunov times, compared with $3.61$ for its noiseless twin, retaining $64\%$ of the reference horizon [Fig.~\ref{fig:hardware}(b)].
The hardware error is larger over most of the forecast window, although its growth rate is similar [Fig.~\ref{fig:hardware}(c)].
This difference is consistent with hardware imperfections, including possible contributions from residual coupling between register copies and nonuniform laser intensity.

\section{Discussion and outlook}\label{sec:discussion}
The results identify feature-map design, the theme of our earlier perspective on quantum reservoir computing~\cite{gyurik2026feature}, as a central determinant of the measurement resources required for autonomous forecasting.
In the shallow configuration studied here, recovering the ideal forecast of \EV\ requires a nominal shot budget of order $10^{10}$ per time step [Fig.~\ref{fig:shot}(b)] under a Gaussian approximation of the sampling noise (a convergence budget in the terminology of Ref.~\cite{khurana2026shots}, to be distinguished from the $10^3$ to $10^5$ shots that resolve the individual observables).
\DFTQRC\ instead reaches horizons comparable to this reference with 60--1000 measured bitstrings, at a different encoding amplitude.
The hardware demonstration confirms that the complete training and forecasting cycle can operate in this low-shot regime: one selected reservoir instance retains about two thirds of its noiseless emulator twin's forecast horizon (Fig.~\ref{fig:hardware}).

This observation extends the role of the feature map beyond the estimation of a prescribed set of observables.
Existing approaches reduce or accommodate sampling error through the choice of outputs, measurement procedures, feature processing, training procedures or memory design~\cite{hu2023eigentasks,khan2021finitely,ahmed2025optimal,baumann2026reorganizing,liu2026practical,wang2026fisher,hahto2025statistics,romancino2026singleshot}.
In the limit of many random orderings, the DFT feature is a deterministic function of the outcome histogram and is approximately a nonlinear function of the sampled single-atom magnetization, with scale $N^{-1/2}$.
The observed benefit therefore requires no information beyond these marginal measurement statistics.
The Fourier implementation costs $O(RN\log N)$ operations per atom and time step, with $R=1000$ here; the approximate closed form provides a direct alternative.
A systematic comparison with other nonlinear maps of the same sampled statistics is a natural next step.

The large-scale neutral-atom reservoir-learning experiments of Kornja\v{c}a \emph{et al.} provide a close hardware precedent~\cite{kornjaca2024large}.
Their feature map uses one- and two-point expectation values for classification and one-step prediction from windows of the true series.
Closer to the present task, Tandon \emph{et al.} combine gate-based quantum reservoirs with an optional classical reservoir layer to forecast corrosion data, feeding each predicted value back into the circuit and reading out single- and two-qubit expectation values~\cite{tandon2025corrosion}.
Relative to both works, the present study adds two elements.
First, it quantifies the shot cost of expectation-value features in closed loop, where the predicted output supplies the next input and sampling errors propagate through the feedback, and it replaces them with features that operate at tens of shots per time step.
Second, it runs the closed loop on a quantum processor: during the forecast, each prediction sets the laser pulses of the next step on the device. Kornja\v{c}a \emph{et al.} ran on hardware but in open loop, with every input taken from the true series, whereas Tandon \emph{et al.} close the loop but report no hardware results.

Encoding and feature map must also be considered jointly.
\EV\ and \DFTQRC\ perform well in distinct amplitude ranges [Fig.~\ref{fig:shot}(c)], despite using the same classical architecture and hyperparameters selected for \EV.
The origin of this opposite behavior remains unresolved.
At $L=2$ to $5$ exact \EV\ yields longer forecasts for every shot number tested.
Its finite-shot requirements at those depths have not been measured.

Parallel register copies reduce the number of sequential repetitions. In the hardware run, six nominally non-interacting copies supplied 60 logical shots in ten repetitions.
Their benefit for operational benchmarking should be assessed together with atom loss, residual interactions and control inhomogeneity.

Further hardware runs across seeds, pulse depths and forecast windows are the next step to generalize this demonstration and make it more robust.
Larger registers raise the separate question of concentration of input-dependent observables~\cite{mcclean2018barren,thanasilp2024exponential,xiong2025fundamental,sannia2025symmetries,mondragon2026concentration}.
In regimes where their variance decreases exponentially with register size, resolving that dependence by direct estimation can require exponentially many shots.
Whether suitable measurement-record features remain useful in that regime is open.

\begin{acknowledgments}
The authors thank the Pasqal Hardware and Pulser teams for their support in the execution of the experiment.
A.S. and R.Z. acknowledge funding from the Spanish State Research Agency through the COQUSY project PID2022-140506NB-C21 and -C22, and the María de Maeztu project CEX2021-001164-M, and CoQuaDis project PCI2024-153446, funded by MICIU/AEI/10.13039/501100011033 and by ERDF, EU. R.Z. also acknowledges the project PID2025-172059NB-C21 funded by MICIU/AEI/10.13039/501100011033.
\end{acknowledgments}

\section*{AI usage statement}
The authors used the AI models Claude Opus~5.5, Claude Fable~5.2 and Claude Sonnet~5.5 (Anthropic) and Astra~6.2 and~6.3 (OpenAI) to assist with the editing and restructuring of the text, the analysis and plotting code, and the preparation of the figures. These tools worked under the direction of the authors, who verified all text, numbers and figures and take full responsibility for the content.

\section*{Data and code availability}
Data can be reproduced with the code that is under Apache 2.0 license: \href{https://github.com/pasqal-io/usra-henryco}{https://github.com/pasqal-io/usra-henryco}.

\clearpage
\onecolumngrid

\setcounter{section}{0}
\setcounter{equation}{0}
\setcounter{figure}{0}
\setcounter{table}{0}
\renewcommand{\thesection}{S\arabic{section}}
\renewcommand{\theequation}{S\arabic{equation}}
\renewcommand{\thefigure}{S\arabic{figure}}
\renewcommand{\thetable}{S\arabic{table}}
\renewcommand{\theHsection}{S\arabic{section}}
\renewcommand{\theHequation}{S\arabic{equation}}
\renewcommand{\theHfigure}{S\arabic{figure}}
\renewcommand{\theHtable}{S\arabic{table}}

\begin{center}
  \textbf{\large Supplemental Material for ``Measurement-efficient hybrid quantum-classical reservoir computing on a Rydberg
processor''}
\end{center}

\noindent\emph{Terminology.} As in the main text, \EV\ and \DFTQRC\ denote the hybrid reservoir computer with the expectation-value feature map and with the discrete-Fourier-transform feature map, and \DFT{$N$} is \DFTQRC\ with $N$ shots per time step. The figures and tables of this Supplemental Material label them ``EV'' and ``DFT@$N$'', except for Fig.~\ref{fig:S-regimes-all}, which uses the main-text names.
\section{Hyperparameter selection and pulse-parameter bounds}

\subsection{Experimental arms}\label{sec:m-arms}

An arm is a configuration that differs in how $M_t$ is produced or in which stream is removed
(Table~\ref{tab:arms}). All Lorenz arms share the same $20$ seeds and the layer counts
$L = 1,\dots,5$, so comparisons are paired on (seed, $L$) and, where applicable, on $s$ and $N$;
each $(s, L)$ cell holds $n = 20$ runs.
The \classarm\ arm sets $W_M = 0$: it removes the quantum stream inside this architecture and is not a
tuned classical baseline; no vector-autoregressive or next-generation reservoir
baseline~\cite{gauthier2021ngrc,bollt2021explaining} was run on these data, and no
classical-comparison claim follows from it.
The \qdrive\ arm sets $W_u = 0$: the data still enter through the pulses and through $\tanh u_t$ in
$R_t$, so it is quantum driven, not quantum only.
The \randarm\ arm replaces $M_t$ by a vector drawn uniformly from $[-1, 1]^{d_M}$ at every step.
The observable subset \msub{1r} keeps the eight one-body values and appends $A z$ with a fixed
random $84\times8$ matrix $A$, which restores $d_M = 92$ with no information beyond the
one-body values; it is the dimension-matched one-body control.

\begin{table*}[t]
\caption{Experimental arms. $N$ is the shots per time step; $L = 1,\dots,5$ and $20$ seeds
unless stated. }
\label{tab:arms}
\footnotesize
\begin{ruledtabular}
\begin{tabular}{llll}
Arm  & $M_t$ & $s$ & $N$ \\
\hline
\EV  & exact $Z$-string values, $d_M = 92$ & $0.02$ to $1$ (six values) & exact \\
EV + noise & eight $\sigma$; $L = 1$ only & $0.045$, $1$ & $\Nt = 1/\sigma^2$ \\
\EVsamp{$N$}  & one-body $\hat z_q$ from $N$ multinomial shots, \msub{1r} & $1$ & $60$, $100$, $1000$ \\
\DFT{$N$}  & DFT features with $R = 1000$ & $0.02$ to $1$ (six values) & $60$, $100$, $1000$ \\
\DFTth & $h_{100}(z_q)/10$ on exact $z_q$ & $1$ & exact \\
\DFTclosed & $\hN(\hat z_q)/\sqrt N$ on sampled $\hat z_q$ & $1$ & $100$ \\
\DFTsign{$N$} & $\mathrm{sign}(\hat z_q)\,\Shat_q$ & $1$ & $60$, $100$, $1000$ \\
\DFTthsign & $\mathrm{sign}(z_q)\,h_{100}(z_q)/10$ on exact $z_q$ & $1$ & exact \\
\DFTtwo{$N$} & 2-D transform per edge & $1$ & $60$, $100$, $1000$ \\
\classarm & $W_M = 0$, exact \EV\ otherwise & $0.045$, $1$ & exact \\
\qdrive & $W_u = 0$, exact \EV\ otherwise & $0.045$, $1$ & exact \\
\randarm & i.i.d.\ uniform on $[-1,1]^{92}$ each step & $0.045$, $1$ & none \\
\EV, $\rhoM = 0.36$ & exact \EV\ with $\rhoM$ reduced from $15$ to $0.36$ & $1$ & exact \\

\end{tabular}
\end{ruledtabular}
\end{table*}
\subsection{Production sweeps}\label{sec:S-sweeps}

The production values $\alpha = 0.4$, $\rhoM = 15$ and $\Ttrain = 1530$ were selected from three sweeps of the single-layer exact-EV model under the earlier Frobenius normalization ($s_F \approx 0.042$) on the QuTiP backend; the same values are used for the DFT feature maps without further tuning.
The sweeps are $\alpha \in \{0.3, \dots, 0.7\}$ over 10 seeds and 10 initial conditions (500 runs), $\rhoM \in \{1, 3, 5, 10, 15, 20\}$ at every $\alpha$ with 5 seeds (150 runs), and $\Ttrain = 800$ to $1800$ in steps of 10 with 5 seeds (505 runs).
The analysis is descriptive, reporting medians, interquartile ranges (IQRs), and individual runs.

\begin{figure}
\centering
\includegraphics{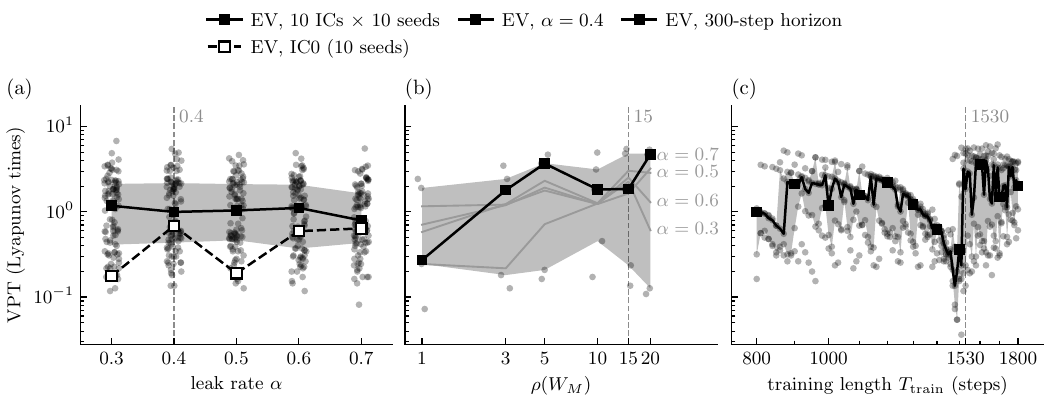}
\caption{Hyperparameter sweeps of the exact-EV model (one layer, Frobenius normalization, $s_F \approx 0.042$, QuTiP; descriptive analysis).
(a) Median VPT (Lyapunov times) against the leak rate $\alpha$ over 10 initial conditions $\times$ 10 seeds (band: IQR; faint points: the 100 runs; confidence intervals use a seed-cluster bootstrap) and on the production initial condition alone (IC0, open).
(b) Median VPT against the measurement radius $\rhoM$ for $\alpha = 0.4$ (band: IQR; points: 5 seeds) and, in gray, for the other $\alpha$ values; $n = 5$ per point.
(c) Median VPT against the training length, 800--1800 steps in steps of 10 ($n = 5$ per point; band: IQR; markers every 100 steps).
The Frobenius constant is computed on each run's training window, so the equivalent max-abs scale $s_F$ ranges from 0.055 ($T = 800$) to 0.039 ($T = 1800$).
Dashed lines mark the production values $\alpha = 0.4$ (median 1.00), $\rhoM = 15$ (1.85 at $\alpha = 0.4$) and $\Ttrain = 1530$ (1.85), chosen by inspection of these sweeps.
Performance is insensitive to $\alpha$ over 0.3--0.6 and lower at 0.7, is lowest at $\rhoM = 1$ at every $\alpha$ (medians $\le 1.16$) and of the same order for $\rhoM \ge 5$. The dependence on training length is non-monotonic, with no demonstrated systematic improvement over the tested range.
The same values are used for DFT without further tuning.}
\label{fig:S-sweeps}
\end{figure}

\paragraph{Leak rate ($n = 100$ runs per value).}
The pooled medians are 1.18 Lyapunov times, 1.00, 1.04, 1.11 and 0.79 for $\alpha = 0.3$ to 0.7; each seed enters ten times, and the seed-cluster interval at $\alpha = 0.4$, [0.49, 1.94] Lyapunov times, overlaps those of the other values.
On the production initial condition alone ($n = 10$) the median at $\alpha = 0.4$ is 0.68 Lyapunov times with order-statistic interval [0.14, 4.82] ([0.15, 5.32]).

\paragraph{Measurement coupling scale ($n = 5$ seeds per point).}
At $\alpha = 0.4$ the medians are 0.27 Lyapunov times (0.30 time units), 1.79 (1.98), 3.68 (4.06), 1.83 (2.02), 1.85 (2.04) and 4.71 (5.20) for $\rhoM = 1$, 3, 5, 10, 15 and 20; with $n = 5$, no finite distribution-free 95\,\% order-statistic interval is available, so the ledger reports the seed range.

\paragraph{Training length ($n = 5$ seeds per point).}
At $\Ttrain = 1530$ the median is 1.85 Lyapunov times (2.04 time units); over the 101 grid points the medians range from 0.14 (0.15 time units, $T = 1480$) to 3.67 (4.05, $T = 1580$).
Because the Frobenius constant grows with the window, this sweep also changes the drive: $s_F$ falls from 0.055 at $T = 800$ to 0.039 at $T = 1800$.

\paragraph{Interpretation and selection procedure.}
The sweeps show limited sensitivity to $\alpha$ over 0.3--0.6 and lower performance at 0.7. Performance is lowest at $\rhoM = 1$ and remains of the same order for $\rhoM \ge 5$. Its dependence on $\Ttrain$ from 800 to 1800 is non-monotonic; the selected training length lies near a local maximum following a local minimum.
The production values were chosen by visual inspection of these sweeps, without a quantitative criterion; no optimality is claimed.
The following settings were fixed before the sweeps and were not tuned: $\eta = 10^{-8}$, $\rho(W_u) = \rho(W_r) = \rho(W^{\mathrm{DE}}) = 0.9$, and the 150-step warm-up, set to approximately 10\% of the training value.

\begin{figure}
\centering
\includegraphics[width=0.45\textwidth]{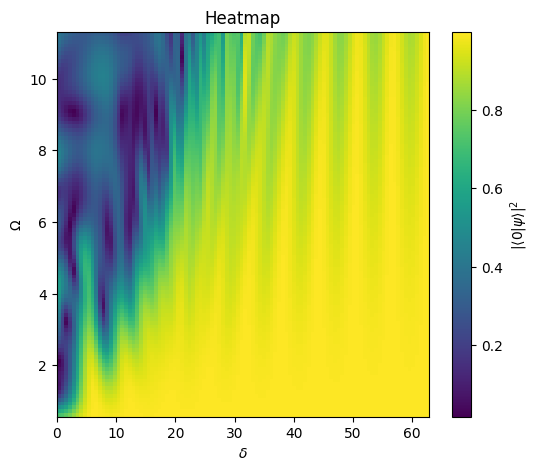}\hfill
\includegraphics[width=0.45\textwidth]{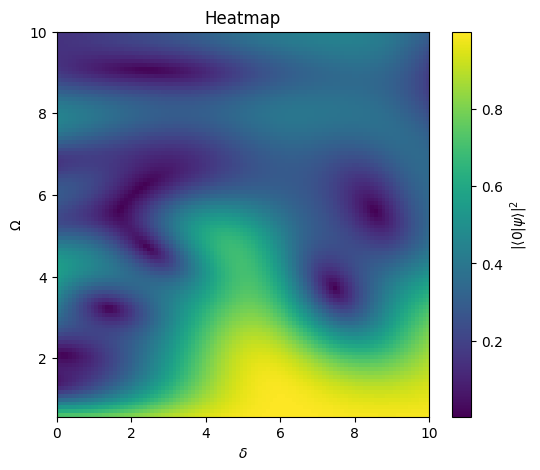}
\caption{Single-pulse heat maps of $|\langle 0|\psi\rangle|^2$ over $\delta$ and $\Omega$ for 8 atom/qubit system. The panels compare the full emulator ranges with ranges bounded by $\Omega=10$ and $\delta=10$.}
\label{fig:S-fidelity}
\end{figure}

\paragraph{Selection of $P_\Omega = P_\delta = 10$.}
The ceilings were chosen from heat maps of the single-pulse fidelity
\begin{equation}
F(\Omega, \delta) = \big|\bra{\psi_0}\, U_G[\Omega, \delta]\, \ket{\psi_0}\big|^2
\label{eq:S-fidelity}
\end{equation}
between the initial state and the state after one global pulse. The maps cover both the full attainable ranges of $\Omega$ and $\delta$ and the restricted range $P = 10$. The bounds were selected by visual inspection to retain variation in the response to the encoded input. Regions of the full-range maps have fidelities near one at large $\delta$ and $\Omega$, whereas the restricted maps show greater variation [Fig.~\ref{fig:S-fidelity}]. This selection is qualitative: fidelity to the initial state is not a direct measure of distinguishability between states prepared from neighboring inputs.

\section{Observable subsets and register size}
\label{sec:S-controls}

\begin{figure}
\centering
\includegraphics{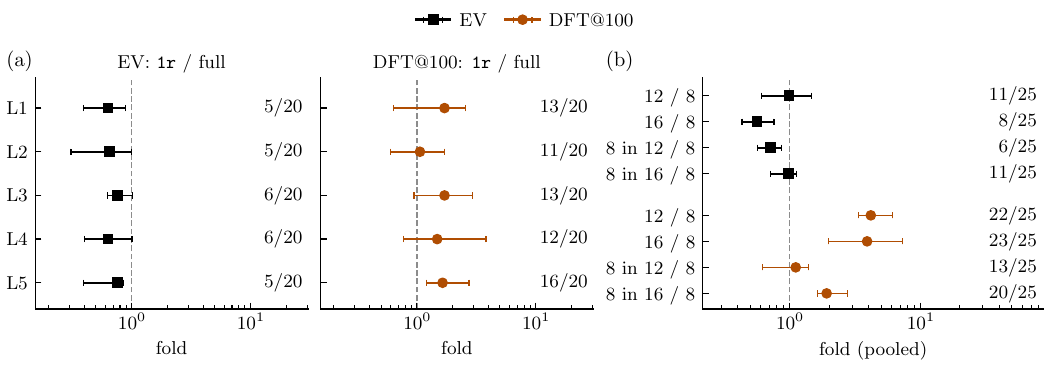}
\caption{Observable subsets and register size.
(a) Paired VPT folds per layer (95\,\% order-statistic CI; numbers are wins/$n$) of the subset \msub{1r} over the full observable set, for \EV\ at $s = 0.045$ and \DFT{100} at $s = 1$; the DFT subsets exist at $N = 100$ only.
(b) Register size, exploratory: pooled folds over $L = 1$--5 (5 seeds, 25 pairs, seed-cluster bootstrap CI, pseudo-replicated); the DFT rows are \DFT{100} only; \EV\ at 12/16 qubits ran with the Frobenius normalization ($s \approx 0.042$) against max-abs $s = 0.045$ at 8 qubits (approximate $s$) and on the emu-sv backend.}
\label{fig:S-controls}
\end{figure}

This section compares observable subsets and register sizes (Fig.~\ref{fig:S-controls}; Tables~\ref{tab:cc6-information} and \ref{tab:cc6-register}).
Comparisons are paired by seed and layer. Per-layer rows contain $n = 20$ seeds; pooled rows include each seed at five layer counts and are identified as pseudo-replicated.

\paragraph{Contribution of correlator features.}
The \msub{1r} arm retains the 8 one-body magnetizations and appends a fixed random projection of them, preserving $d_M = 92$ and the reservoir size without introducing additional information.
For \EV\ at $s = 0.045$ the pooled fold of \msub{1r} over the full set is 0.68 [0.61, 0.78] (27/100), consistent with a useful contribution from the correlator features; for \DFT{100} at $s = 1$ it is 1.56 [1.09, 1.77] (65/100), whereas its 2- and 3-body entries are already linear combinations of the one-body features (per-layer rows in Fig.~\ref{fig:S-controls}a and Table~\ref{tab:cc6-information}).
The DFT subset exists at $N = 100$ only.

\paragraph{Register size (exploratory).}
Registers of 12 and 16 atoms were simulated with 5 seeds per layer on the emu-sv backend, and their \EV\ runs used the Frobenius normalization ($s \approx 0.042$) against the 8-qubit reference at $s = 0.045$. The resulting comparison combines approximately matched $s$ values and different simulation backends, with 25 pseudo-replicated pairs per pooled row. It is therefore exploratory.
Pooled over layers, \DFT{100} at $s = 1$ has paired VPT folds of 4.2 [3.4, 6.1] from 8 to 12 atoms and 3.9 [2.0, 7.3] from 8 to 16, whereas \EV\ gives 0.99 [0.61, 1.47] and 0.56 [0.43, 0.76] (8-in-12 and 8-in-16 rows in Table~\ref{tab:cc6-register}); these intervals are indicative because they are based on only 5 independent seed clusters.

\section{Double-scroll benchmark}
\label{sec:S-doublescroll}

\paragraph{System and preprocessing.}
The second benchmark uses the double-scroll circuit and parameter values of Gauthier \emph{et al.}~\cite{gauthier2021ngrc},
\begin{equation}
\dot V_1 = \frac{V_1}{R_1} - \frac{\Delta V}{R_2} - 2 I_r \sinh(\beta\,\Delta V),\qquad
\dot V_2 = \frac{\Delta V}{R_2} + 2 I_r \sinh(\beta\,\Delta V) - I,\qquad
\dot I = V_2 - R_4 I,
\label{eq:S-doublescroll}
\end{equation}
with $\Delta V = V_1 - V_2$, $R_1 = 1.2$, $R_2 = 3.44$, $R_4 = 0.193$, $\beta = 11.6$ and $I_r = 2.25\e{-5}$, integrated with DOP853 at relative tolerance $10^{-10}$ from the on-attractor initial condition obtained in the reference code after a 500-unit transient and sampled at $dt = 0.1$; its nonlinearity ($\sinh$) is odd and non-polynomial, in contrast to the even bilinear terms of Lorenz-63.
Because $V_1$ and $I$ peak together, max-abs normalization would allow $\|u_t\|_2$ to reach about $1.25\,s$ and produce $|y| > 1$ for about 15\,\% of the random $W^{\mathrm{DE}}$ draws at $s = 1$; the double scroll is therefore normalized by the largest per-step $\ell_2$ norm over the training window,
\begin{equation}
u_t = s\,\frac{d_t}{\max_{t' \le \Ttrain} \|d_{t'}\|_2},
\label{eq:S-norm-l2}
\end{equation}
which bounds $|y| \le 0.9\,s$ for any $W^{\mathrm{DE}}$ of largest singular value 0.9.
Warm-up, training length, nominal horizon and cap are those of Lorenz-63; $s$ is the $\ell_2$ scale here and the max-abs scale for Lorenz, and the two are not comparable across data sets.

\paragraph{Lyapunov time.}
The Lyapunov spectrum was evaluated using the QR method~\cite{benettin1980lyapunov} on the production vector field: the state and three tangent vectors are integrated together with DOP853, re-orthonormalized by QR at fixed intervals, and the exponents are the time averages of $\log|R_{ii}|$ over $T = 10^5$ time units, after checking the analytic Jacobian against finite differences.
The result is $(0.09150 \pm 0.00036,\ -0.00003,\ -13.657)$, whose sum equals the time-averaged trace of the Jacobian, $-13.565$; hence $\lmax = 0.0915$ and $T_\lambda = 10.93$ time units, so that $dt = 0.1$ gives about 110 samples per Lyapunov time, the same density as for Lorenz-63.

\paragraph{Compared models.}
Only \EV\ and \DFT{N}, $N \in \{60, 100, 1000\}$, were evaluated ($s \in \{0.045, 1\}$, $L = 1$--5, 20 seeds, hyperparameters transferred from Lorenz without further tuning); \DFTth, the \classarm, \qdrive\ and \randarm\ controls and the Gaussian noise sweep were not evaluated on this benchmark. The feature-map decomposition and shot-threshold analysis therefore apply only to Lorenz-63.

\begin{figure}
\centering
\includegraphics{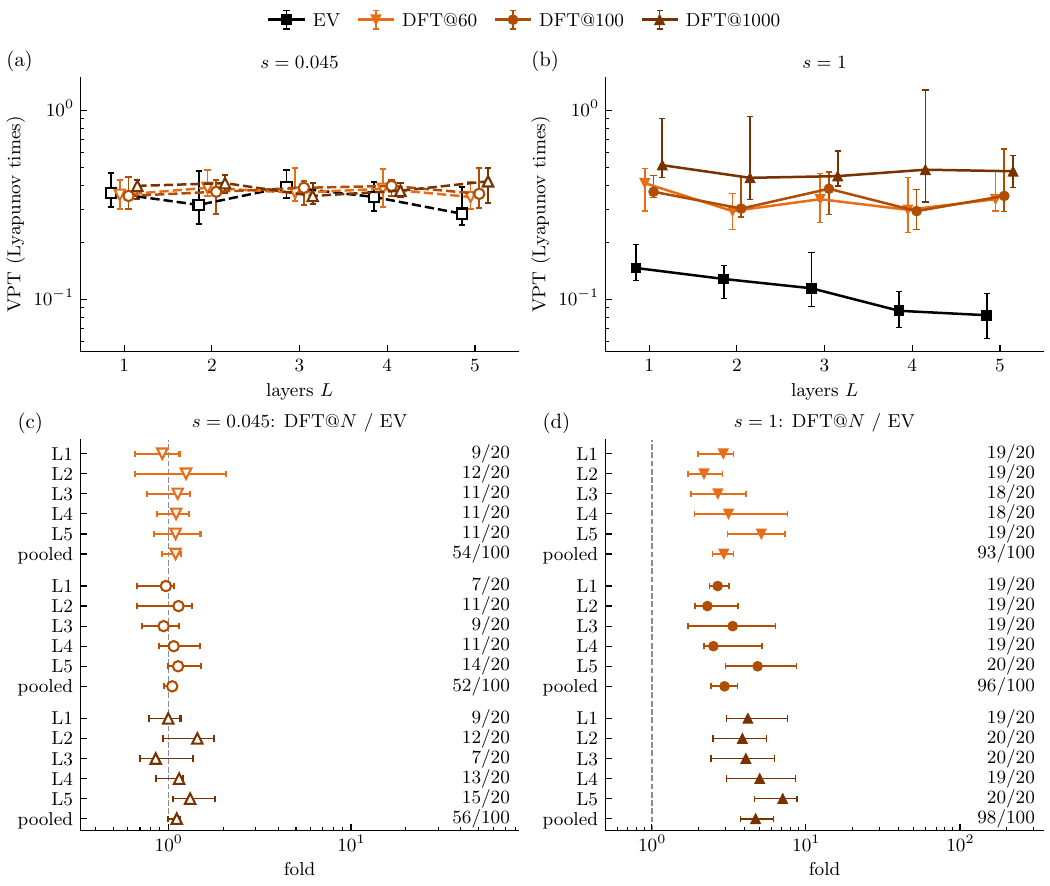}
\caption{Double scroll.
(a, b) Median VPT (Lyapunov times; $\lmax = 0.0915$) with IQR per layer for \EV\ and \DFT{60}/\DFT{100}/\DFT{1000} at $s = 0.045$ (open) and $s = 1$ (filled).
(c, d) Paired fold of \DFT{N} over \EV\ at the same $s$, per layer and pooled (95\,\% order-statistic CI); numbers are wins/$n$.
Pooled folds at $s = 1$: 2.94, 2.97, 4.72 ($N = 60$, 100, 1000); at $s = 0.045$: 1.10, 1.05, 1.11.
Groups of rows are $N = 60$, 100, 1000 (top to bottom).
$n = 20$ seeds per layer.}
\label{fig:S-doublescroll}
\end{figure}

\paragraph{Results.}
At the common $s = 1$, DFT produces longer prediction horizons than \EV\ at every tested $N$: the pooled folds are 2.94 [2.48, 3.38], 2.97 [2.42, 3.59] and 4.72 [3.77, 6.16] for $N = 60$, 100 and 1000 (Fig.~\ref{fig:S-doublescroll}c, d).
At the common $s = 0.045$, the comparisons do not establish a difference: the pooled folds are 1.10 [0.92, 1.17], 1.05 [0.95, 1.10] and 1.11 [1.00, 1.16], and the one per-layer interval that excludes 1 (\DFT{1000} at $L = 5$, 1.32 [1.06, 1.80]) has $p_{\mathrm{Holm}}$ 0.33.
Unlike Lorenz-63, \EV\ at weak drive does not improve with depth here, so best-of-each (\DFT{N} at $s = 1$ over \EV\ at $s = 0.045$) gives 1.02 [0.86, 1.14] for \DFT{60}, 1.03 [0.87, 1.11] for \DFT{100} and 1.43 [1.23, 1.73] for \DFT{1000} pooled; per layer \DFT{1000} is 1.34 to 1.68, with only $L = 5$ Holm-significant ($p_{\mathrm{Holm}}$ 0.0095).
The absolute horizons are short: the pooled medians are 0.34 Lyapunov times (3.75 time units) for \EV\ at $s = 0.045$, 0.11 (1.25) for \EV\ at $s = 1$, and 0.32 (3.5), 0.36 (3.9) and 0.46 (5.0) for \DFT{60}, \DFT{100} and \DFT{1000} at $s = 1$; every cell median lies below 0.52 Lyapunov times.
The comparison at strong encoding amplitude follows the pattern observed for Lorenz-63: DFT retains longer prediction horizons than \EV. Improvements relative to \EV\ at its favorable operating point are more modest.

\section{DFT variants: sign, DFT2 and the closed form on sampled counts}
\label{sec:S-variants}

\paragraph{Definitions.}
Three variants were evaluated at $s = 1$, $L = 1$--5 and 20 seeds.
\DFTsign{N} multiplies each one-body feature $\Shat_q$ by $\mathrm{sign}(\hat z_q)$, with $\hat z_q = 1 - 2\hat p_q$ estimated from the same $N$ shots; \DFTthsign\ applies the exact sign to the closed form on the exact magnetization (the $N = 100$ scale).
\DFTtwo{N} replaces the one-dimensional transform along the shot axis by a two-dimensional inverse transform over the $|g| \times N$ sub-array of the qubits in each edge $g$, followed by the same averaging.
\DFTclosed\ evaluates $\hN(\hat z_q)/\sqrt N$ on the sampled magnetization with $N$ the actual shot count; it was run at $N = 100$ only.

\paragraph{Expected effect of the sign.}
For $N$ shots, a normal approximation to the binomial distribution gives the following estimate of the sign-error probability:
\begin{equation}
P_{\mathrm{err}} \simeq \Phi\!\left(-\frac{|z|\sqrt N}{\sqrt{1 - z^2}}\right),
\label{eq:S-signerr}
\end{equation}
where $\Phi$ is the standard-normal cumulative distribution function.
The probability approaches $\tfrac12$ as $z \to 0$ and becomes small away from zero (the argument has magnitude about 7.6 at $z = -0.7$, $N = 60$); a sign reversal changes the feature by $2\Shat_q$, making steps with small $|z_q|$ particularly susceptible to this error. A tied sample, $\hat z_q = 0$, instead gives a zero feature under the sign convention used here.
Independently of estimation, $\mathrm{sign}(z)\,\hN(z)$ is discontinuous at $z = 0$ and introduces jumps in the feature sequence whenever a magnetization crosses zero; this applies to the exact-sign variant too.

\begin{figure}
\centering
\includegraphics{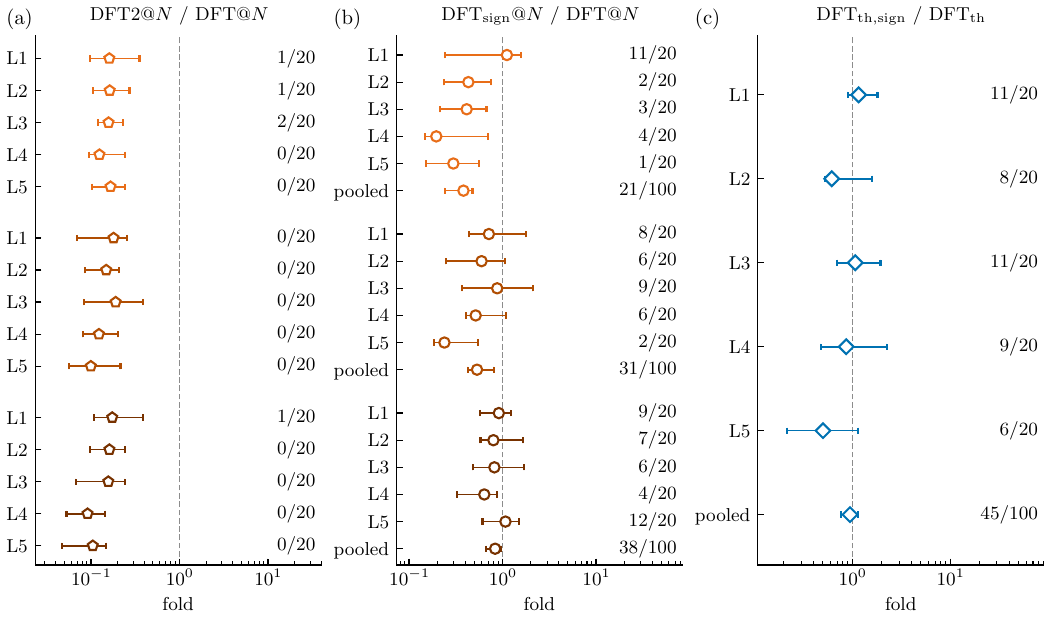}
\caption{DFT2 and sign variants at $s = 1$.
Paired VPT folds (95\,\% order-statistic CI); numbers are wins/$n$.
Row groups are $N = 60$, 100, 1000 from top.
(a) \DFTtwo{N} over \DFT{N}.
(b) \DFTsign{N} over \DFT{N}; pooled 0.38 [0.24, 0.48], 0.53 [0.42, 0.80], 0.83 [0.66, 0.97].
(c) \DFTthsign\ over \DFTth; pooled 0.95 [0.77, 1.15].
$n = 20$ seeds per layer.}
\label{fig:S-variants}
\end{figure}

\paragraph{Results.}
Restoring the sign from sampled shots reduces prediction performance, with a smaller reduction at larger $N$: the pooled folds of \DFTsign{N} over \DFT{N} are 0.38 [0.24, 0.48], 0.53 [0.42, 0.80] and 0.83 [0.66, 0.97] for $N = 60$, 100 and 1000 (Fig.~\ref{fig:S-variants}b).
The exact-sign comparison does not establish a reduction in performance: \DFTthsign\ over \DFTth\ is 0.95 [0.77, 1.15] pooled, with no layer trend shown (Spearman $-0.18$ [$-0.36$, 0.02]).
The exact-sign control suggests that sign-estimation errors near $z \approx 0$ contribute to the reduction, since this control retains the same discontinuity. These comparisons do not isolate the causal contribution of either effect. They provide no evidence that restoring the sign improves performance on this task.

\DFTtwo{N} gives shorter prediction horizons at every tested layer and shot count: its fold over \DFT{N} lies between 0.09 and 0.19 with 0 to 2 wins of 20 in every cell (Fig.~\ref{fig:S-variants}a, Table~\ref{tab:cc6-si-dft2}).
The transform along the qubit axis depends on the ordering of qubit labels, whereas the interaction graph is determined by the distances $R_{ij}$ rather than by $|i - j|$. Some DFT2 features may therefore depend on an arbitrary indexing convention. A random-relabeling control was not performed, so the origin of this variant's reduced performance remains unresolved.

\paragraph{Closed form on the sampled counts.}
\DFTclosed\ at $N = 100$ gives performance close to that of \DFT{100}: the pooled fold is 1.00 [0.97, 1.06] and the per-layer folds run from 0.94 [0.70, 1.11] to 1.14 [0.70, 1.68].
Formal equivalence within [0.8, 1.25] is shown by TOST at $L = 2$ only ($p_{\mathrm{Holm}}$ 0.030), using the conservative interval appropriate to $n = 20$ (Sec.~\ref{sec:S-statistics}). Overall, no difference is established and the pooled interval lies within $\pm 6\,\%$. These results support the analytical approximation as a computational substitute for the permutation-and-transform pipeline, whose cost per step scales as $R \times N \log N$.

\section{Gaussian approximation to finite-sampling errors in EV}
\label{sec:S-surrogate}

The main-text shot-budget sweep uses a simulator-only surrogate that adds independent Gaussian noise of variance $1/\Nt$ to all 92 exact expectation values and clips the result to $[-1, 1]$,
\begin{equation}
\tilde M_t = \mathrm{clip}\big(M_t + \sigma\,\xi_t,\,-1,\,1\big),\qquad \xi_t \sim \mathcal N(0, I),\qquad \Nt = 1/\sigma^2.
\label{eq:S-evnoise}
\end{equation}
The nominal count $\Nt=\sigma^{-2}$ corresponds to the maximum Pauli-string sampling variance, attained when $\langle P\rangle=0$.
The same $\sigma$ is used for all observables and time steps.
At $L=1$ we evaluate eight noise amplitudes from $10^{-1}$ to $10^{-6}$, spanning nominal budgets from $10^2$ to $10^{12}$ shots per time step. This approximation neglects the observable dependence of the binomial variance $(1 - \langle P\rangle^2)/N$ of each Pauli string and the correlations between strings measured on the same shots. The factor $c = \langle 1 - \langle P_i\rangle^2\rangle_{i,t} = 0.845$ at $s = 0.045$ converts the nominal count $\Nt$ to the effective count $\Neff = c\Nt$ by matching the mean-square feature error.
Averaged over the 92 observables and the training steps at $s = 0.045$, $L = 1$, $c = 0.845$ [0.841, 0.848] over $n = 20$ seeds, and $0.53$, $0.80$ and $0.91$ for the one-, two- and three-body strings.
Clipping is rare: the fraction of training-phase entries clipped at $\pm 1$ is $1.7\e{-4}$ at $s = 0.045$ and $2.0\e{-3}$ at $s = 1$ for $\sigma = 0.1$, and zero at every smaller $\sigma$.

An initial comparison with multinomial sampling uses \EVsamp{N}, which estimates the one-body expectation values from $N$ sampled shots (observable set \msub{1r}) at $s = 1$. A full-observable comparison at $s = 0.045$ is presented below.
At $N = 100$, $L = 1$ (Fig.~\ref{fig:S-surrogate}) the surrogate (EV + noise, $\sigma = 0.1$, full observable set) and \EVsamp{100} give the same median VPT, 0.032 Lyapunov times (0.035 time units) each, from different observable sets and against different references: the surrogate's paired fold over exact \EV\ (full set) is 0.43 [0.19, 1.25] with 6/20 wins, and the sampled arm's fold over exact \EV\ \msub{1r} is 0.21 [0.11, 0.38] with 1/20 wins.
The two fold changes cannot quantify agreement between the surrogate and multinomial sampling because they use different references: exact \EV\ with the full set has a median of 0.054 Lyapunov times (0.06 time units) here and exact \EV\ \msub{1r} 0.131 (0.145), indicating that both comparisons are close to the lower limit of the forecasting metric at this operating point.

\begin{figure}
\centering
\includegraphics{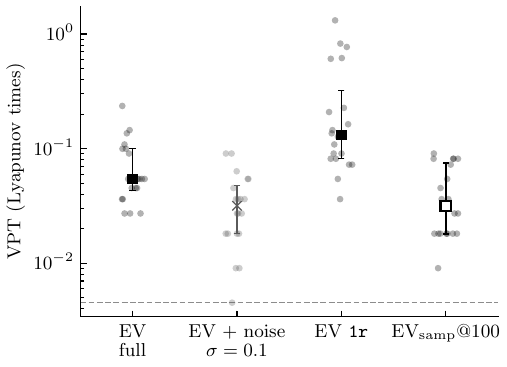}
\caption{Gaussian surrogate and multinomial sampling of EV ($L = 1$, $s = 1$).
Median VPT (Lyapunov times) with IQR and the 20 seeds (one $\VPT = 0$ run drawn at the half-step floor, dashed line).
The surrogate (EV + noise, $\sigma = 0.1$, $\Nt = 100$, full observable set) and \EVsamp{100} (\msub{1r}) have the same median, 0.032 Lyapunov times each.
Paired folds at $L = 1$: EV + noise over exact \EV\ (full set) 0.43); \EVsamp{100} over exact \EV\ \msub{1r} 0.21. The two folds use different references and are not a surrogate-versus-multinomial comparison.}
\label{fig:S-surrogate}
\end{figure}

\begin{figure}
\centering
\includegraphics{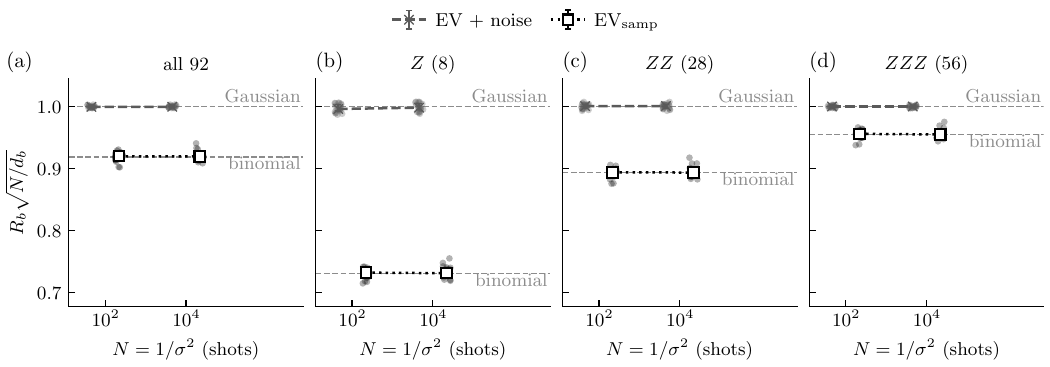}
\caption{Feature error of the Gaussian surrogate and of multinomial sampling, by body order ($s = 0.045$, $L = 1$).
Root-mean-square distance $R_b$ [Eq.~\eqref{eq:S-Rb}] between the noisy and the exact feature vector over the 1530 training steps, normalised by $\sqrt{d_b/N}$, for (a) all 92 strings, (b) the 8 one-body, (c) the 28 two-body and (d) the 56 three-body strings; EV + noise at $\sigma = 1/\sqrt N$ and \EVsamp{N}, same seeds and same exact trajectory.
Median with IQR over 20 seeds; points are the seeds.
Dashed lines: the Gaussian expectation 1 and the binomial expectation $\sqrt{c_b}$ (median over seeds).
Paired fold $R_{\mathrm{samp}}/R_{\mathrm{gauss}}$ at $N = 10^4$: 0.920 [0.917, 0.922] (all), 0.736 [0.729, 0.740] ($Z$), 0.893 [0.890, 0.899] ($ZZ$), 0.956 [0.953, 0.958] ($ZZZ$); $N = 100$ in the text.}
\label{fig:S-surrogate-noise}
\end{figure}

\paragraph{Feature error at $s = 0.045$.}
To assess the surrogate at the operating point used for the main-text shot-budget sweep, the exact \EV\ runs at $s = 0.045$, $L = 1$ (full observable set, the same 20 seeds) were repeated with all 92 Pauli-$Z$ strings estimated from the same $N$ sampled shots per step, at $N = 100$ and $10^4$, the shot counts corresponding to $\sigma = 0.1$ and $0.01$ of Eq.~\eqref{eq:S-evnoise}.
The training phase is teacher-forced, so the exact feature vector $M_t$ is the same in the three arms and $\tilde M_t - M_t$ isolates the feature error.
For each block $b$ of $d_b$ strings (all 92, and the 8 one-, 28 two- and 56 three-body strings) we take the root-mean-square distance over the 1530 training steps,
\begin{equation}
R_b = \Big\langle \big\lVert \tilde M_{b,t} - M_{b,t} \big\rVert_2^2 \Big\rangle_t^{1/2},
\label{eq:S-Rb}
\end{equation}
whose square has expectation $d_b/N$ for the unclipped surrogate at $\sigma = 1/\sqrt N$ and $c_b\,d_b/N$ for $N$-shot sampling, with $c_b = \langle 1 - \langle P_i\rangle^2\rangle_{i\in b,\,t}$, because each shot supplies an outcome $\pm 1$ for every string.
Both arms follow these expectations (Fig.~\ref{fig:S-surrogate-noise}).
Normalised by $\sqrt{d_b/N}$, the surrogate gives 1.00 in every block at both $N$.
Sampling gives 0.92, 0.73, 0.89 and 0.96 for the full vector and the one-, two- and three-body strings at both $N$ (medians over seeds), against $\sqrt{c_b} = 0.92$, 0.73, 0.89 and 0.95.
The standardised residuals $(\tilde M - M)/\sqrt{(1 - M^2)/N}$ of the sampled arm, pooled over seeds and steps, have $|\mathrm{mean}| \le 0.0013$ and variance between 0.997 and 1.006 in every block, consistent with the expected binomial variance of each sampled string.
The sampled error is smaller in 20 of 20 seeds for every block and both $N$; at $N = 100$ the paired fold $R_{\mathrm{samp}}/R_{\mathrm{gauss}}$ (median over seeds, 95\,\% bootstrap CI) is 0.919 [0.917, 0.922] for the full vector, 0.732 [0.731, 0.736] for the one-body, 0.894 [0.893, 0.897] for the two-body and 0.955 [0.952, 0.959] for the three-body strings ($N = 10^4$ in the caption of Fig.~\ref{fig:S-surrogate-noise}).
At equal $N$ the surrogate therefore overstates the feature error of $N$ shots by $1/\sqrt{c_b}$. The discrepancy is largest for the one-body strings, whose expectation values lie closest to $\pm 1$, and smallest for the three-body strings.
For the full vector the squared fold, $0.919^2 = 0.845$, equals $c$, so the surrogate at $\Nt$ and sampling at $\Neff = c\Nt$ shots have the same mean-square feature error.
The expectation of $R_b^2$ is a sum of individual variances and is therefore insensitive to correlations between strings estimated from the same shots. This comparison checks the marginal error scale of the surrogate; it does not validate the assumption of independence across strings.

\paragraph{Limits of the check.}
All values in Fig.~\ref{fig:S-surrogate} lie within a factor of about four of the half-step floor. Agreement in this range provides limited evidence about forecasting at $s = 0.045$.
Figure~\ref{fig:S-surrogate-noise} tests the feature error at $s = 0.045$: there the surrogate's error is the multinomial error scaled by $1/\sqrt{c_b}$, as the conversion $\Neff = c\Nt$ assumes.
This test does not assess correlations between strings, which do not enter $R_b$, or their effect on forecasting. The sampled runs cover only two shot counts, and their VPT is not analysed here. The main-text shot threshold therefore remains an estimate obtained with the surrogate at $L = 1$, $s = 0.045$; independence across strings is its principal approximation.

\paragraph{Shot threshold quoted in the main text.}
In the shot-budget sweep of main-text Fig.~2(b), the median VPT of \EV\ at $s = 0.045$, $L = 1$ approaches its exact reference at $\Nt\sim10^{10}$.
The variance calibration $\Neff=c\Nt$, with $c=0.845$, gives $\Neff=8.4\times10^9$ effective shots.
Equivalently, the required noise amplitude is approximately $10^{-5}$, as indicated by the upper axis of that figure.
The broad variation across seeds makes this an order-of-magnitude estimate rather than a sharp threshold.
At $\Nt=10^{12}$ the median exceeds the exact reference, within the spread across seeds.

\section{Statistical methods and tables}
\label{sec:S-statistics}

\paragraph{Pairing and effect size.}
All model variants share seeds and layer counts. Each comparison is paired by (seed, layer) and by the remaining settings ($s$, $N$, observable set), except for the quantities explicitly varied in that comparison.
Per-layer comparisons ($n = 20$ pairs) are primary. Pooled rows combine the five layers (100 pairs), with each seed represented five times; they are labeled pseudo-replicated and use seed-cluster bootstrap confidence intervals. Their Wilcoxon $p$ values treat repeated seeds as independent, are excluded from the Holm families, and are not used for confirmatory inference.
The effect size is the paired fold of main-text Eq.~(15): the ratio of the two VPTs on the same seed, summarized by the median of its logarithm and converted back into a ratio,
\begin{equation}
\Delta_j = \log_{10}\VPT^{\mathrm{arm}}_j - \log_{10}\VPT^{\mathrm{ref}}_j,\qquad \mathrm{fold} = 10^{\mathrm{median}_j\,\Delta_j},
\label{eq:S-fold}
\end{equation}
with $\VPT = 0$ replaced by $dt/2$ before taking logarithms (13 of the 8590 in-scope runs); fold $> 1$ indicates a longer prediction horizon, and wins/$n$ counts pairs with a longer horizon in the evaluated variant, a $\VPT = 0$ run counting as a loss.

\paragraph{Confidence intervals.}
The primary confidence interval for a per-layer fold change or median is the distribution-free order-statistic interval of the median, whose achieved coverage at $n = 20$ is 95.9\,\%; a percentile bootstrap is secondary.

\paragraph{Tests and families.}
Differences are tested with the two-sided Wilcoxon signed-rank test with zero-split ties, Holm-adjusted~\cite{holm1979simple} within the family named in each table caption (one family per panel of the comparison list, for example F3-best for Table~\ref{tab:cc6-best-of-each} and F6-info for Table~\ref{tab:cc6-information}).
Lock-on rates are compared with the exact McNemar test on the paired indicators $\VPT > \tau$, and proportions carry Wilson score intervals~\cite{wilson1927probable}.
Trends with layer count or register size are summarized by Spearman $\rho$, with a Fisher-$z$ interval that treats runs as independent and a seed-cluster interval that accounts for their repeated use; Kruskal--Wallis and Friedman are supplementary.
Equivalence is claimed only from a TOST row~\cite{schuirmann1987tost}: two one-sided sign tests against the margin [0.8, 1.25], equivalent when the 90\,\% interval lies inside the margin and $p_{\mathrm{Holm}} \le 0.05$; at $n = 20$ the 90\,\% order-statistic interval coincides with the 95\,\% one, which makes the equivalence test conservative. Confidence intervals are reported to show the magnitude and uncertainty of each comparison.

\paragraph{Decision rule.}
A fold of 1 means that the two variants forecast equally far.
A difference is stated when the 95\,\% interval of the fold excludes 1, that is, when the interval lies entirely above 1 or entirely below 1; an interval containing 1 does not establish a difference and is not evidence of equivalence.
When the Wilcoxon test and the order-statistic interval give different conclusions, the interval rule is used. Their targets differ: the signed-rank test concerns a symmetric shift, whereas the order-statistic interval concerns the median.

\paragraph{Thresholds of the shot-budget sweep.}
K2 is the nominal $\Nt$, evaluated on the sampled shot-count grid, at which the surrogate's median VPT over seeds reaches the median VPT of exact \EV\ at $s = 0.045$, $L = 1$.
K3 is the interpolated $\Nt$ at which the median paired $\log_{10}$ fold of the surrogate over exact \EV\ (same seed) reaches $\log_{10} 0.8$, the lower edge of the equivalence margin.
Both are bootstrapped over seeds; a resample whose curve never reaches its target inside the grid is censored above the largest tested value ($10^{12}$) and the percentile interval carries a censored upper bound where needed: 24.9\,\% of the K2 resamples and 0.3\,\% of the K3 resamples are censored.
On synthetic 20-seed ladders with a known knee, the 95\,\% bootstrap intervals cover it in 98.8\,\% (K2) and 95.8\,\% (K3) of 1000 trials.

\begin{figure*}
\centering
\includegraphics{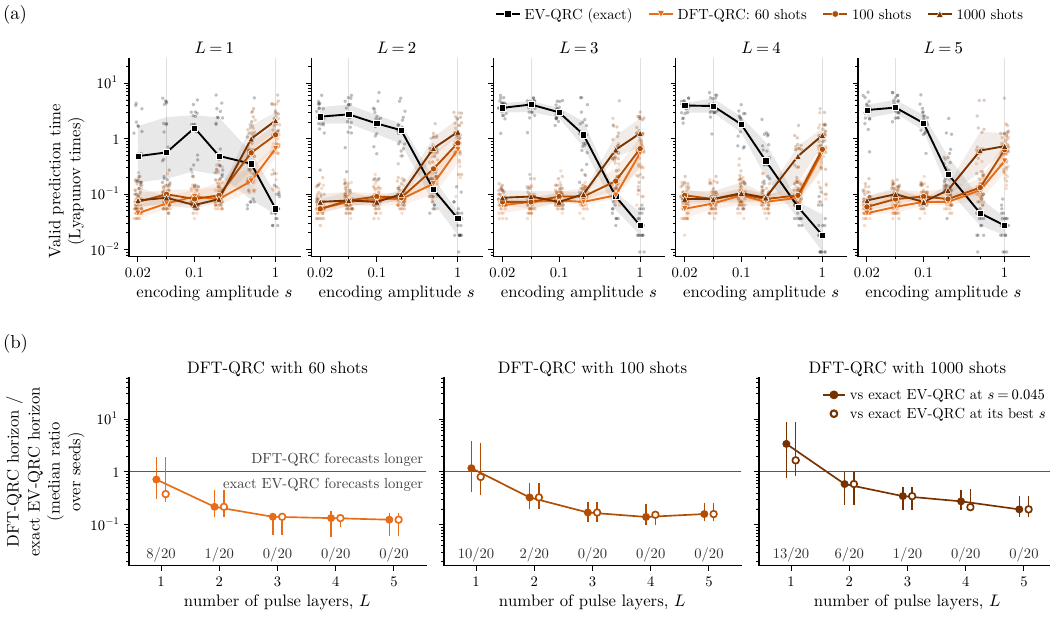}
\caption{Encoding dependence and depth dependence of \EV\ and \DFTQRC\ for all pulse depths.
(a) Valid prediction time against the encoding amplitude $s$ for $L = 1$ to $5$ pulse layers.
Black squares: exact \EV; orange to brown: \DFTQRC\ with $60$, $100$ and $1000$ shots per time step.
Lines and markers: median over the $20$ seeds; bands: interquartile range; faint points: individual seeds.
Vertical guides mark $s = 0.045$ and $s = 1$.
(b) Forecast horizon of \DFTQRC\ at $s = 1$ relative to exact \EV, against the number of pulse layers, for each shot number (paired fold change).
Filled markers: relative to \EV\ at $s = 0.045$ (Table~\ref{tab:cc6-best-of-each}); open markers: relative to \EV\ at its best $s$ for each $L$, selected retrospectively from the same seeds (Table~\ref{tab:cc6-best-s}).
Bars: $95\,\%$ order-statistic confidence intervals of the median; for the open markers, these do not account for amplitude selection. Numbers: seeds, out of $20$, on which \DFTQRC\ forecasts longer (filled markers).
The horizontal line marks a fold of $1$, that is, equal forecast horizons.}
\label{fig:S-regimes-all}
\end{figure*}

\paragraph{Collective sensitivity of the EV features.}
The large shot threshold cannot be attributed to the resolution of a single observable.
For each observable, $N_i^* = \langle 1 - \langle P_i\rangle^2\rangle_t / \mathrm{Var}_t\langle P_i\rangle$ is the shot number at which the shot-noise variance of main-text Eq.~(7) equals the temporal variance of the exact signal.
Over the 20 seeds and 92 observables at $s = 0.045$, $L = 1$, the median $N_i^*$ is $5.7\e{3}$ and the 95th percentile $1.2\e{5}$; the knee K2 lies more than four decades above the 95th percentile, and every observable is resolved at K2.
The exact feature stream contains combinations of the 92 observables with very small temporal variance: the $92 \times 92$ temporal covariance of the exact stream has numerical rank 21 (median over seeds) with a median kept eigenvalue of $7\e{-12}$, and at K2 only 8.5 of these directions are resolved above the shot noise.
At $s = 1$, these diagnostics change substantially (median $N_i^* = 44$ shots, rank 59.5), yet \EV\ has short prediction horizons even without sampling noise.
\paragraph{All pulse depths.}
Figure~\ref{fig:S-regimes-all}(a) repeats the data of main-text Fig.~2(c) for reference. Panel (b) gives the paired fold changes at each depth; its open markers determine the matched depth quoted in main-text Sec.~III\,B.

\paragraph{Tables.}
The following tables are generated from the ledger by the paired-statistics notebook with unchanged numerical entries; their captions name the family and the interval method of each row.

Table~\ref{tab:cc6-best-of-each} compares \DFT{N} at $s = 1$ against exact \EV\ at $s = 0.045$, per layer and pooled.
\begin{table*}
\centering\footnotesize
\setlength{\tabcolsep}{4pt}
\caption{DFT at $s=1$ vs exact EV at fixed $s=0.045$ (B2). Fold $=10^{\mathrm{median}\,\Delta}$, $\Delta=\log_{10}$VPT$_{\rm arm}-\log_{10}$VPT$_{\rm ref}$ (VPT $=0$ floored at $dt/2$); fold $>1$ = arm better. Per-layer CI: order statistics ($n=20$, coverage 95.9\%); pooled: seed-cluster bootstrap, $p$ overstated (pseudo-replicated) and not Holm-adjusted. $p$: two-sided Wilcoxon signed-rank (zsplit); $p_{\rm Holm}$ within family F3-best.}
\label{tab:cc6-best-of-each}
\begin{adjustbox}{max width=\textwidth}
\begin{tabular}{llcrrrrrrrr}
\toprule
Arm & Reference & $L$ & $n$ & Med.\ arm, $\lambda$ (t.u.) & Med.\ ref., $\lambda$ (t.u.) & Fold [95\% CI] & Wins & $p$ & $p_{\rm Holm}$ & $r_{\rm rb}$ \\
\midrule
DFT@1000, $s=1$ & EV, $s=0.045$ & 1 & 20 & 2.12 (2.34) & 0.566 (0.625) & 3.4 [0.768, 8.72] & 13/20 & 0.0049 & 0.019 & $+0.70$ \\
DFT@1000, $s=1$ & EV, $s=0.045$ & 2 & 20 & 1.33 (1.46) & 2.75 (3.04) & 0.591 [0.242, 1.02] & 6/20 & 0.033 & 0.098 & $-0.54$ \\
DFT@1000, $s=1$ & EV, $s=0.045$ & 3 & 20 & 1.25 (1.39) & 4.14 (4.57) & 0.349 [0.189, 0.524] & 1/20 & $3.8\times10^{-6}$ & $2.9\times10^{-5}$ & $-0.99$ \\
DFT@1000, $s=1$ & EV, $s=0.045$ & 4 & 20 & 1.16 (1.27) & 3.88 (4.29) & 0.278 [0.191, 0.463] & 0/20 & $1.9\times10^{-6}$ & $2.9\times10^{-5}$ & $-1.00$ \\
DFT@1000, $s=1$ & EV, $s=0.045$ & 5 & 20 & 0.734 (0.81) & 3.65 (4.03) & 0.196 [0.138, 0.353] & 0/20 & $1.9\times10^{-6}$ & $2.9\times10^{-5}$ & $-1.00$ \\
DFT@1000, $s=1$ & EV, $s=0.045$ & pooled & 100 & 1.25 (1.38) & 3.51 (3.87) & 0.414 [0.314, 0.485] & 20/100 & $5.4\times10^{-7}$ & -- & $-0.58$ \\
\midrule
DFT@100, $s=1$ & EV, $s=0.045$ & 1 & 20 & 1.18 (1.3) & 0.566 (0.625) & 1.18 [0.418, 3.85] & 10/20 & 0.36 & 0.72 & $+0.23$ \\
DFT@100, $s=1$ & EV, $s=0.045$ & 2 & 20 & 0.838 (0.925) & 2.75 (3.04) & 0.33 [0.202, 0.613] & 2/20 & $2.6\times10^{-4}$ & 0.0013 & $-0.86$ \\
DFT@100, $s=1$ & EV, $s=0.045$ & 3 & 20 & 0.661 (0.73) & 4.14 (4.57) & 0.171 [0.113, 0.266] & 0/20 & $1.9\times10^{-6}$ & $2.9\times10^{-5}$ & $-1.00$ \\
DFT@100, $s=1$ & EV, $s=0.045$ & 4 & 20 & 0.643 (0.71) & 3.88 (4.29) & 0.141 [0.1, 0.246] & 0/20 & $1.9\times10^{-6}$ & $2.9\times10^{-5}$ & $-1.00$ \\
DFT@100, $s=1$ & EV, $s=0.045$ & 5 & 20 & 0.634 (0.7) & 3.65 (4.03) & 0.16 [0.118, 0.26] & 0/20 & $1.9\times10^{-6}$ & $2.9\times10^{-5}$ & $-1.00$ \\
DFT@100, $s=1$ & EV, $s=0.045$ & pooled & 100 & 0.702 (0.775) & 3.51 (3.87) & 0.228 [0.17, 0.278] & 12/100 & $1.1\times10^{-11}$ & -- & $-0.78$ \\
\midrule
DFT@60, $s=1$ & EV, $s=0.045$ & 1 & 20 & 0.666 (0.735) & 0.566 (0.625) & 0.72 [0.312, 1.89] & 8/20 & 0.47 & 0.72 & $-0.19$ \\
DFT@60, $s=1$ & EV, $s=0.045$ & 2 & 20 & 0.639 (0.705) & 2.75 (3.04) & 0.219 [0.142, 0.45] & 1/20 & $5.7\times10^{-6}$ & $3.4\times10^{-5}$ & $-0.98$ \\
DFT@60, $s=1$ & EV, $s=0.045$ & 3 & 20 & 0.553 (0.61) & 4.14 (4.57) & 0.142 [0.0655, 0.162] & 0/20 & $1.9\times10^{-6}$ & $2.9\times10^{-5}$ & $-1.00$ \\
DFT@60, $s=1$ & EV, $s=0.045$ & 4 & 20 & 0.566 (0.625) & 3.88 (4.29) & 0.134 [0.0596, 0.179] & 0/20 & $1.9\times10^{-6}$ & $2.9\times10^{-5}$ & $-1.00$ \\
DFT@60, $s=1$ & EV, $s=0.045$ & 5 & 20 & 0.394 (0.435) & 3.65 (4.03) & 0.125 [0.0602, 0.17] & 0/20 & $1.9\times10^{-6}$ & $2.9\times10^{-5}$ & $-1.00$ \\
DFT@60, $s=1$ & EV, $s=0.045$ & pooled & 100 & 0.562 (0.62) & 3.51 (3.87) & 0.16 [0.146, 0.18] & 9/100 & $3.8\times10^{-15}$ & -- & $-0.91$ \\
\bottomrule
\end{tabular}
\end{adjustbox}
\end{table*}

Table~\ref{tab:cc6-best-s} repeats it against exact \EV\ at its best $s$ per layer, with a selection-aware interval that re-selects $s^*$ in every seed resample.
\begin{table*}
\centering\footnotesize
\setlength{\tabcolsep}{4pt}
\caption{DFT at $s=1$ vs exact EV at its best $s$ per layer, $s^*$ selected post hoc on the same 20 seeds (B3). The order-statistic CI and $p$ ignore the selection; the selection-aware CI re-selects $s^*$ in every seed resample. Holm within F3-bestS.}
\label{tab:cc6-best-s}
\begin{adjustbox}{max width=\textwidth}
\begin{tabular}{llcrrrrrrrr}
\toprule
Arm & Reference & $L$ & $n$ & Med.\ arm, $\lambda$ (t.u.) & Med.\ ref., $\lambda$ (t.u.) & Fold [95\% CI] & Sel.-aware CI & Wins & $p$ & $p_{\rm Holm}$ \\
\midrule
DFT@1000, $s=1$ & EV, $s^*=0.1$ & 1 & 20 & 2.12 (2.34) & 1.57 (1.73) & 1.66 [0.828, 8.73] & [0.828, 8.05] & 12/20 & 0.033 & 0.13 \\
DFT@1000, $s=1$ & EV, $s^*=0.045$ & 2 & 20 & 1.33 (1.46) & 2.75 (3.04) & 0.591 [0.242, 1.02] & [0.244, 0.929] & 6/20 & 0.033 & 0.13 \\
DFT@1000, $s=1$ & EV, $s^*=0.045$ & 3 & 20 & 1.25 (1.39) & 4.14 (4.57) & 0.349 [0.189, 0.524] & [0.198, 0.526] & 1/20 & $3.8\times10^{-6}$ & $3.4\times10^{-5}$ \\
DFT@1000, $s=1$ & EV, $s^*=0.02$ & 4 & 20 & 1.16 (1.27) & 3.98 (4.39) & 0.216 [0.191, 0.476] & [0.191, 0.402] & 1/20 & $3.8\times10^{-6}$ & $3.4\times10^{-5}$ \\
DFT@1000, $s=1$ & EV, $s^*=0.045$ & 5 & 20 & 0.734 (0.81) & 3.65 (4.03) & 0.196 [0.138, 0.353] & [0.143, 0.32] & 0/20 & $1.9\times10^{-6}$ & $2.9\times10^{-5}$ \\
\midrule
DFT@100, $s=1$ & EV, $s^*=0.1$ & 1 & 20 & 1.18 (1.3) & 1.57 (1.73) & 0.806 [0.366, 3.54] & [0.426, 3.34] & 9/20 & 0.7 & 0.7 \\
DFT@100, $s=1$ & EV, $s^*=0.045$ & 2 & 20 & 0.838 (0.925) & 2.75 (3.04) & 0.33 [0.202, 0.613] & [0.215, 0.592] & 2/20 & $2.6\times10^{-4}$ & 0.0013 \\
DFT@100, $s=1$ & EV, $s^*=0.045$ & 3 & 20 & 0.661 (0.73) & 4.14 (4.57) & 0.171 [0.113, 0.266] & [0.0989, 0.249] & 0/20 & $1.9\times10^{-6}$ & $2.9\times10^{-5}$ \\
DFT@100, $s=1$ & EV, $s^*=0.02$ & 4 & 20 & 0.643 (0.71) & 3.98 (4.39) & 0.155 [0.0985, 0.173] & [0.101, 0.222] & 1/20 & $9.5\times10^{-6}$ & $5.7\times10^{-5}$ \\
DFT@100, $s=1$ & EV, $s^*=0.045$ & 5 & 20 & 0.634 (0.7) & 3.65 (4.03) & 0.16 [0.118, 0.26] & [0.122, 0.235] & 0/20 & $1.9\times10^{-6}$ & $2.9\times10^{-5}$ \\
\midrule
DFT@60, $s=1$ & EV, $s^*=0.1$ & 1 & 20 & 0.666 (0.735) & 1.57 (1.73) & 0.382 [0.274, 1.93] & [0.275, 1.75] & 7/20 & 0.16 & 0.33 \\
DFT@60, $s=1$ & EV, $s^*=0.045$ & 2 & 20 & 0.639 (0.705) & 2.75 (3.04) & 0.219 [0.142, 0.45] & [0.15, 0.333] & 1/20 & $5.7\times10^{-6}$ & $4.0\times10^{-5}$ \\
DFT@60, $s=1$ & EV, $s^*=0.045$ & 3 & 20 & 0.553 (0.61) & 4.14 (4.57) & 0.142 [0.0655, 0.162] & [0.0797, 0.159] & 0/20 & $1.9\times10^{-6}$ & $2.9\times10^{-5}$ \\
DFT@60, $s=1$ & EV, $s^*=0.02$ & 4 & 20 & 0.566 (0.625) & 3.98 (4.39) & 0.134 [0.0893, 0.159] & [0.0727, 0.164] & 0/20 & $1.9\times10^{-6}$ & $2.9\times10^{-5}$ \\
DFT@60, $s=1$ & EV, $s^*=0.045$ & 5 & 20 & 0.394 (0.435) & 3.65 (4.03) & 0.125 [0.0602, 0.17] & [0.0682, 0.168] & 0/20 & $1.9\times10^{-6}$ & $2.9\times10^{-5}$ \\
\bottomrule
\end{tabular}
\end{adjustbox}
\end{table*}

Table~\ref{tab:cc6-information} compares the subset \msub{1r} with the full set for \EV\ and \DFT{100}.
\begin{table*}
\centering\footnotesize
\setlength{\tabcolsep}{4pt}
\caption{Where the information sits (E1b, E2b): one-body values + random projection to 92 (1r) against the full feature map. DFT subsets exist at $N=100$ only. Equivalence margin $[0.8, 1.25]\times$; sign-test TOST, equivalent when $p_{\rm Holm}\le0.05$ ($p_{\rm TOST}\le0.05$ unadjusted $\Leftrightarrow$ 90\% CI inside the margin). The Holm family F6-info also contains the 1/1r Wilcoxon tests (ledger CC6.E1a, CC6.E2a).}
\label{tab:cc6-information}
\begin{adjustbox}{max width=\textwidth}
\begin{tabular}{llcrrrrrrlrr}
\toprule
Arm & Reference & $L$ & $n$ & Med.\ arm, $\lambda$ (t.u.) & Med.\ ref., $\lambda$ (t.u.) & Fold [95\% CI] & Fold [90\% CI] & Wins & Test & $p$ & $p_{\rm Holm}$ \\
\midrule
EV (1r), $s=0.045$ & EV, $s=0.045$ & 1 & 20 & 0.485 (0.535) & 0.566 (0.625) & 0.632 [0.392, 0.889] & 0.632 [0.392, 0.889] & 5/20 & TOST & 0.98 & 1 \\
EV (1r), $s=0.045$ & EV, $s=0.045$ & 2 & 20 & 1.55 (1.71) & 2.75 (3.04) & 0.649 [0.309, 0.998] & 0.649 [0.309, 0.998] & 5/20 & TOST & 0.75 & 1 \\
EV (1r), $s=0.045$ & EV, $s=0.045$ & 3 & 20 & 2.98 (3.29) & 4.14 (4.57) & 0.759 [0.624, 1.02] & 0.759 [0.624, 1.02] & 6/20 & TOST & 0.75 & 1 \\
EV (1r), $s=0.045$ & EV, $s=0.045$ & 4 & 20 & 2.74 (3.02) & 3.88 (4.29) & 0.634 [0.399, 1.01] & 0.634 [0.399, 1.01] & 6/20 & TOST & 0.98 & 1 \\
EV (1r), $s=0.045$ & EV, $s=0.045$ & 5 & 20 & 2.48 (2.74) & 3.65 (4.03) & 0.758 [0.393, 0.862] & 0.758 [0.393, 0.862] & 5/20 & TOST & 0.75 & 1 \\
\midrule
DFT@100 (1r), $s=1$ & DFT@100, $s=1$ & 1 & 20 & 1.96 (2.16) & 1.18 (1.3) & 1.71 [0.639, 2.55] & 1.71 [0.639, 2.55] & 13/20 & TOST & 0.94 & 1 \\
DFT@100 (1r), $s=1$ & DFT@100, $s=1$ & 2 & 20 & 1.24 (1.37) & 0.838 (0.925) & 1.06 [0.603, 1.71] & 1.06 [0.603, 1.71] & 11/20 & TOST & 0.25 & 1 \\
DFT@100 (1r), $s=1$ & DFT@100, $s=1$ & 3 & 20 & 1.17 (1.29) & 0.661 (0.73) & 1.71 [0.946, 2.92] & 1.71 [0.946, 2.92] & 13/20 & TOST & 0.87 & 1 \\
DFT@100 (1r), $s=1$ & DFT@100, $s=1$ & 4 & 20 & 1.03 (1.14) & 0.643 (0.71) & 1.48 [0.776, 3.81] & 1.48 [0.776, 3.81] & 12/20 & TOST & 0.75 & 1 \\
DFT@100 (1r), $s=1$ & DFT@100, $s=1$ & 5 & 20 & 1.05 (1.15) & 0.634 (0.7) & 1.65 [1.2, 2.75] & 1.65 [1.2, 2.75] & 16/20 & TOST & 0.98 & 1 \\
\bottomrule
\end{tabular}
\end{adjustbox}
\end{table*}

Table~\ref{tab:cc6-register} gives the exploratory register-size rows (5 seeds, approximate $s$ for \EV, emu-sv backend).
\begin{table*}
\centering\footnotesize
\setlength{\tabcolsep}{4pt}
\caption{Register size (E6, exploratory; 5 seeds, pooled over layers, seed-cluster bootstrap CI with 5 clusters). EV at 12/16 qubits and 8-in-12/16 ran under Frobenius normalisation ($s\approx0.042$) vs the 8-qubit reference at $s=0.045$ (approx-$s$); 12/16-qubit runs used emu-sv, 8-qubit runs QuTiP. $p$ exploratory, not adjusted.}
\label{tab:cc6-register}
\begin{adjustbox}{max width=\textwidth}
\begin{tabular}{llcrrrrrr}
\toprule
Arm & Reference & $L$ & $n$ & Med.\ arm, $\lambda$ (t.u.) & Med.\ ref., $\lambda$ (t.u.) & Fold [95\% CI] & Wins & $p$ (expl.) \\
\midrule
EV, $s=0.042$, 12 q & EV, $s=0.045$ & pooled & 25 & 3.17 (3.5) & 4.16 (4.59) & 0.989 [0.612, 1.47] & 11/25 & 0.69 \\
EV, $s=0.042$, 16 q & EV, $s=0.045$ & pooled & 25 & 1.88 (2.07) & 4.16 (4.59) & 0.562 [0.433, 0.759] & 8/25 & 0.0034 \\
\midrule
EV, $s=0.042$, 8-in-12 q & EV, $s=0.045$ & pooled & 25 & 2.4 (2.65) & 4.16 (4.59) & 0.713 [0.568, 0.868] & 6/25 & 0.053 \\
EV, $s=0.042$, 8-in-16 q & EV, $s=0.045$ & pooled & 25 & 2.96 (3.27) & 4.16 (4.59) & 0.981 [0.715, 1.13] & 11/25 & 0.29 \\
\midrule
EV, $s=0.042$, 12 q & EV, $s=0.042$, 8-in-12 q & pooled & 25 & 3.17 (3.5) & 2.4 (2.65) & 1.15 [0.897, 1.67] & 15/25 & 0.26 \\
EV, $s=0.042$, 16 q & EV, $s=0.042$, 8-in-16 q & pooled & 25 & 1.88 (2.07) & 2.96 (3.27) & 0.789 [0.53, 1.01] & 10/25 & 0.039 \\
\midrule
DFT@1000, $s=1$, 12 q & DFT@1000, $s=1$ & pooled & 25 & 2.36 (2.61) & 1.21 (1.34) & 2.09 [1.61, 2.21] & 20/25 & $3.8\times10^{-4}$ \\
DFT@1000, $s=1$, 16 q & DFT@1000, $s=1$ & pooled & 25 & 2.52 (2.78) & 1.21 (1.34) & 1.46 [1.33, 2.92] & 20/25 & 0.0012 \\
DFT@100, $s=1$, 12 q & DFT@100, $s=1$ & pooled & 25 & 2.07 (2.28) & 0.589 (0.65) & 4.17 [3.38, 6.12] & 22/25 & $1.5\times10^{-6}$ \\
DFT@100, $s=1$, 16 q & DFT@100, $s=1$ & pooled & 25 & 2.3 (2.54) & 0.589 (0.65) & 3.91 [1.97, 7.29] & 23/25 & $2.6\times10^{-6}$ \\
DFT@60, $s=1$, 12 q & DFT@60, $s=1$ & pooled & 25 & 1.2 (1.33) & 0.607 (0.67) & 2.01 [1.53, 2.41] & 22/25 & $3.8\times10^{-5}$ \\
DFT@60, $s=1$, 16 q & DFT@60, $s=1$ & pooled & 25 & 2.14 (2.36) & 0.607 (0.67) & 4.25 [3.24, 5.09] & 22/25 & $2.0\times10^{-6}$ \\
\midrule
DFT@1000, $s=1$, 8-in-12 q & DFT@1000, $s=1$ & pooled & 25 & 2.32 (2.56) & 1.21 (1.34) & 1.74 [1.32, 2.38] & 17/25 & 0.0091 \\
DFT@1000, $s=1$, 8-in-16 q & DFT@1000, $s=1$ & pooled & 25 & 2.6 (2.87) & 1.21 (1.34) & 2.14 [1.25, 2.34] & 21/25 & $1.6\times10^{-4}$ \\
DFT@100, $s=1$, 8-in-12 q & DFT@100, $s=1$ & pooled & 25 & 0.689 (0.76) & 0.589 (0.65) & 1.11 [0.616, 1.39] & 13/25 & 0.65 \\
DFT@100, $s=1$, 8-in-16 q & DFT@100, $s=1$ & pooled & 25 & 1.24 (1.37) & 0.589 (0.65) & 1.92 [1.64, 2.75] & 20/25 & 0.0025 \\
DFT@60, $s=1$, 8-in-12 q & DFT@60, $s=1$ & pooled & 25 & 0.562 (0.62) & 0.607 (0.67) & 0.971 [0.395, 1.55] & 12/25 & 0.37 \\
DFT@60, $s=1$, 8-in-16 q & DFT@60, $s=1$ & pooled & 25 & 0.607 (0.67) & 0.607 (0.67) & 0.889 [0.676, 1.39] & 11/25 & 0.62 \\
\midrule
DFT@1000, $s=1$, 12 q & DFT@1000, $s=1$, 8-in-12 q & pooled & 25 & 2.36 (2.61) & 2.32 (2.56) & 1.02 [0.659, 1.45] & 13/25 & 0.75 \\
DFT@1000, $s=1$, 16 q & DFT@1000, $s=1$, 8-in-16 q & pooled & 25 & 2.52 (2.78) & 2.6 (2.87) & 0.853 [0.638, 1.53] & 10/25 & 0.44 \\
DFT@100, $s=1$, 12 q & DFT@100, $s=1$, 8-in-12 q & pooled & 25 & 2.07 (2.28) & 0.689 (0.76) & 2.71 [2.27, 3.27] & 23/25 & $8.3\times10^{-7}$ \\
DFT@100, $s=1$, 16 q & DFT@100, $s=1$, 8-in-16 q & pooled & 25 & 2.3 (2.54) & 1.24 (1.37) & 2.32 [1.72, 2.84] & 19/25 & $4.9\times10^{-4}$ \\
DFT@60, $s=1$, 12 q & DFT@60, $s=1$, 8-in-12 q & pooled & 25 & 1.2 (1.33) & 0.562 (0.62) & 2.44 [1.69, 5.79] & 21/25 & $1.8\times10^{-5}$ \\
DFT@60, $s=1$, 16 q & DFT@60, $s=1$, 8-in-16 q & pooled & 25 & 2.14 (2.36) & 0.607 (0.67) & 3.49 [2.13, 4.03] & 23/25 & $3.0\times10^{-7}$ \\
\bottomrule
\end{tabular}
\end{adjustbox}
\end{table*}

Table~\ref{tab:cc6-si-floor} compares the ladder with the \classarm\ arm at the same $s$, the classical-control baseline, at $s = 0.045$ and $s = 1$.
\begin{table*}
\centering\footnotesize
\setlength{\tabcolsep}{4pt}
\caption{Gaussian-noise ladder vs the classical floor (\texttt{class} at the same $s$), $L=1$ (A2: $s=0.045$, family F2-floor; S2: $s=1$, family SI-floor1). Equivalence margin $[0.8, 1.25]\times$; sign-test TOST, equivalent when $p_{\rm Holm}\le0.05$ ($p_{\rm TOST}\le0.05$ unadjusted $\Leftrightarrow$ 90\% CI inside the margin).}
\label{tab:cc6-si-floor}
\begin{adjustbox}{max width=\textwidth}
\begin{tabular}{llcrrrrrrrr}
\toprule
Arm & Reference & $L$ & $n$ & Med.\ arm, $\lambda$ (t.u.) & Med.\ ref., $\lambda$ (t.u.) & Fold [90\% CI] & 95\% CI & Wins & $p_{\rm TOST}$ & $p_{\rm Holm}$ \\
\midrule
EV + noise, $s=0.045$, $\sigma=0.1$ & class, $s=0.045$ & 1 & 20 & 0.0362 (0.04) & 0.0544 (0.06) & 0.667 [0.5, 1] & [0.5, 1] & 5/20 & 0.75 & 1 \\
EV + noise, $s=0.045$, $\sigma=0.01$ & class, $s=0.045$ & 1 & 20 & 0.0453 (0.05) & 0.0544 (0.06) & 0.732 [0.5, 1] & [0.5, 1] & 4/20 & 0.75 & 1 \\
EV + noise, $s=0.045$, $\sigma=0.001$ & class, $s=0.045$ & 1 & 20 & 0.0861 (0.095) & 0.0544 (0.06) & 1.39 [1, 2.83] & [1, 2.83] & 14/20 & 0.59 & 1 \\
EV + noise, $s=0.045$, $\sigma=0.003$ & class, $s=0.045$ & 1 & 20 & 0.0544 (0.06) & 0.0544 (0.06) & 0.935 [0.714, 1.5] & [0.714, 1.5] & 8/20 & 0.13 & 0.53 \\
\midrule
EV + noise, $s=1$, $\sigma=0.1$ & class, $s=1$ & 1 & 20 & 0.0317 (0.035) & 0.136 (0.15) & 0.212 [0.154, 0.4] & [0.154, 0.4] & 0/20 & 1 & 1 \\
EV + noise, $s=1$, $\sigma=0.01$ & class, $s=1$ & 1 & 20 & 0.0453 (0.05) & 0.136 (0.15) & 0.38 [0.235, 0.643] & [0.235, 0.643] & 1/20 & 1 & 1 \\
EV + noise, $s=1$, $\sigma=0.001$ & class, $s=1$ & 1 & 20 & 0.0544 (0.06) & 0.136 (0.15) & 0.392 [0.267, 0.714] & [0.267, 0.714] & 2/20 & 1 & 1 \\
EV + noise, $s=1$, $\sigma=0.0001$ & class, $s=1$ & 1 & 20 & 0.0544 (0.06) & 0.136 (0.15) & 0.392 [0.333, 0.688] & [0.333, 0.688] & 1/20 & 0.99 & 1 \\
EV + noise, $s=1$, $\sigma=1e-05$ & class, $s=1$ & 1 & 20 & 0.0544 (0.06) & 0.136 (0.15) & 0.392 [0.333, 0.688] & [0.333, 0.688] & 1/20 & 1 & 1 \\
EV + noise, $s=1$, $\sigma=1e-06$ & class, $s=1$ & 1 & 20 & 0.0544 (0.06) & 0.136 (0.15) & 0.392 [0.333, 0.688] & [0.333, 0.688] & 1/20 & 1 & 1 \\
EV + noise, $s=1$, $\sigma=0.003$ & class, $s=1$ & 1 & 20 & 0.0634 (0.07) & 0.136 (0.15) & 0.469 [0.267, 0.905] & [0.267, 0.905] & 4/20 & 0.94 & 1 \\
EV + noise, $s=1$, $\sigma=0.0003$ & class, $s=1$ & 1 & 20 & 0.0544 (0.06) & 0.136 (0.15) & 0.392 [0.286, 0.75] & [0.286, 0.75] & 2/20 & 0.99 & 1 \\
\bottomrule
\end{tabular}
\end{adjustbox}
\end{table*}

Table~\ref{tab:cc6-si-commons} gives \DFT{N} against \EV\ at the common $s = 1$, where the reference is close to the lower limit of the forecasting metric. These comparisons are specific to that operating point and do not establish performance relative to an optimized EV reference.
\begin{table*}
\centering\footnotesize
\setlength{\tabcolsep}{4pt}
\caption{DFT vs EV at the common $s=1$ (S1; reference at the floor). Fold $=10^{\mathrm{median}\,\Delta}$, $\Delta=\log_{10}$VPT$_{\rm arm}-\log_{10}$VPT$_{\rm ref}$ (VPT $=0$ floored at $dt/2$); fold $>1$ = arm better. Per-layer CI: order statistics ($n=20$, coverage 95.9\%); pooled: seed-cluster bootstrap, $p$ overstated (pseudo-replicated) and not Holm-adjusted. $p$: two-sided Wilcoxon signed-rank (zsplit); $p_{\rm Holm}$ within family SI-commons.}
\label{tab:cc6-si-commons}
\begin{adjustbox}{max width=\textwidth}
\begin{tabular}{llcrrrrrrrr}
\toprule
Arm & Reference & $L$ & $n$ & Med.\ arm, $\lambda$ (t.u.) & Med.\ ref., $\lambda$ (t.u.) & Fold [95\% CI] & Wins & $p$ & $p_{\rm Holm}$ & $r_{\rm rb}$ \\
\midrule
DFT@1000, $s=1$ & EV, $s=1$ & 1 & 20 & 2.12 (2.34) & 0.0544 (0.06) & 34.5 [21.8, 53.2] & 20/20 & $1.9\times10^{-6}$ & $2.9\times10^{-5}$ & $+1.00$ \\
DFT@1000, $s=1$ & EV, $s=1$ & 2 & 20 & 1.33 (1.46) & 0.0362 (0.04) & 47.9 [17.9, 64.5] & 20/20 & $1.9\times10^{-6}$ & $2.9\times10^{-5}$ & $+1.00$ \\
DFT@1000, $s=1$ & EV, $s=1$ & 3 & 20 & 1.25 (1.39) & 0.0272 (0.03) & 46.2 [22, 70] & 20/20 & $1.9\times10^{-6}$ & $2.9\times10^{-5}$ & $+1.00$ \\
DFT@1000, $s=1$ & EV, $s=1$ & 4 & 20 & 1.16 (1.27) & 0.0181 (0.02) & 41.5 [27.6, 109] & 20/20 & $1.9\times10^{-6}$ & $2.9\times10^{-5}$ & $+1.00$ \\
DFT@1000, $s=1$ & EV, $s=1$ & 5 & 20 & 0.734 (0.81) & 0.0272 (0.03) & 26.1 [16.5, 64] & 20/20 & $1.9\times10^{-6}$ & $2.9\times10^{-5}$ & $+1.00$ \\
DFT@1000, $s=1$ & EV, $s=1$ & pooled & 100 & 1.25 (1.38) & 0.0362 (0.04) & 39.1 [28.5, 50.8] & 100/100 & $3.9\times10^{-18}$ & -- & $+1.00$ \\
\midrule
DFT@100, $s=1$ & EV, $s=1$ & 1 & 20 & 1.18 (1.3) & 0.0544 (0.06) & 19 [10.2, 32.7] & 20/20 & $1.9\times10^{-6}$ & $2.9\times10^{-5}$ & $+1.00$ \\
DFT@100, $s=1$ & EV, $s=1$ & 2 & 20 & 0.838 (0.925) & 0.0362 (0.04) & 26.2 [17, 45.5] & 20/20 & $1.9\times10^{-6}$ & $2.9\times10^{-5}$ & $+1.00$ \\
DFT@100, $s=1$ & EV, $s=1$ & 3 & 20 & 0.661 (0.73) & 0.0272 (0.03) & 19.8 [11.3, 33] & 20/20 & $1.9\times10^{-6}$ & $2.9\times10^{-5}$ & $+1.00$ \\
DFT@100, $s=1$ & EV, $s=1$ & 4 & 20 & 0.643 (0.71) & 0.0181 (0.02) & 25 [15.2, 36.5] & 20/20 & $8.8\times10^{-5}$ & $1.8\times10^{-4}$ & $+1.00$ \\
DFT@100, $s=1$ & EV, $s=1$ & 5 & 20 & 0.634 (0.7) & 0.0272 (0.03) & 22.4 [18, 38.2] & 20/20 & $1.9\times10^{-6}$ & $2.9\times10^{-5}$ & $+1.00$ \\
DFT@100, $s=1$ & EV, $s=1$ & pooled & 100 & 0.702 (0.775) & 0.0362 (0.04) & 21.3 [19.2, 27] & 100/100 & $3.9\times10^{-18}$ & -- & $+1.00$ \\
\midrule
DFT@60, $s=1$ & EV, $s=1$ & 1 & 20 & 0.666 (0.735) & 0.0544 (0.06) & 7.81 [4.67, 15.8] & 19/20 & $3.8\times10^{-6}$ & $2.9\times10^{-5}$ & $+0.99$ \\
DFT@60, $s=1$ & EV, $s=1$ & 2 & 20 & 0.639 (0.705) & 0.0362 (0.04) & 13.8 [9.38, 31.5] & 20/20 & $1.9\times10^{-6}$ & $2.9\times10^{-5}$ & $+1.00$ \\
DFT@60, $s=1$ & EV, $s=1$ & 3 & 20 & 0.553 (0.61) & 0.0272 (0.03) & 13 [5.5, 26.7] & 20/20 & $8.8\times10^{-5}$ & $1.8\times10^{-4}$ & $+1.00$ \\
DFT@60, $s=1$ & EV, $s=1$ & 4 & 20 & 0.566 (0.625) & 0.0181 (0.02) & 21.4 [8.5, 36.5] & 20/20 & $1.9\times10^{-6}$ & $2.9\times10^{-5}$ & $+1.00$ \\
DFT@60, $s=1$ & EV, $s=1$ & 5 & 20 & 0.394 (0.435) & 0.0272 (0.03) & 16.1 [7.67, 27] & 20/20 & $1.9\times10^{-6}$ & $2.9\times10^{-5}$ & $+1.00$ \\
DFT@60, $s=1$ & EV, $s=1$ & pooled & 100 & 0.562 (0.62) & 0.0362 (0.04) & 13.7 [11.1, 16.1] & 99/100 & $4.0\times10^{-18}$ & -- & $+1.00$ \\
\bottomrule
\end{tabular}
\end{adjustbox}
\end{table*}

Table~\ref{tab:cc6-si-subsets} compares the intermediate observable subsets \msub{12} and \msub{12s} with the full set.
\begin{table*}
\centering\footnotesize
\setlength{\tabcolsep}{4pt}
\caption{Observable subsets 12 and 12s vs full, same arm, $s$ and $N$ (S3). Fold $=10^{\mathrm{median}\,\Delta}$, $\Delta=\log_{10}$VPT$_{\rm arm}-\log_{10}$VPT$_{\rm ref}$ (VPT $=0$ floored at $dt/2$); fold $>1$ = arm better. Per-layer CI: order statistics ($n=20$, coverage 95.9\%); pooled: seed-cluster bootstrap, $p$ overstated (pseudo-replicated) and not Holm-adjusted. $p$: two-sided Wilcoxon signed-rank (zsplit); $p_{\rm Holm}$ within family SI-subsets.}
\label{tab:cc6-si-subsets}
\begin{adjustbox}{max width=\textwidth}
\begin{tabular}{llcrrrrrrrr}
\toprule
Arm & Reference & $L$ & $n$ & Med.\ arm, $\lambda$ (t.u.) & Med.\ ref., $\lambda$ (t.u.) & Fold [95\% CI] & Wins & $p$ & $p_{\rm Holm}$ & $r_{\rm rb}$ \\
\midrule
DFT@100 (12), $s=0.045$ & DFT@100, $s=0.045$ & 1 & 20 & 0.0362 (0.04) & 0.0997 (0.11) & 0.4 [0.333, 0.5] & 0/20 & $8.8\times10^{-5}$ & 0.002 & $-1.00$ \\
DFT@100 (12), $s=0.045$ & DFT@100, $s=0.045$ & 2 & 20 & 0.0362 (0.04) & 0.077 (0.085) & 0.542 [0.4, 0.714] & 3/20 & $7.8\times10^{-4}$ & 0.011 & $-0.86$ \\
DFT@100 (12), $s=0.045$ & DFT@100, $s=0.045$ & 3 & 20 & 0.0453 (0.05) & 0.0725 (0.08) & 0.577 [0.5, 0.857] & 1/20 & $5.1\times10^{-4}$ & 0.0076 & $-0.89$ \\
DFT@100 (12), $s=0.045$ & DFT@100, $s=0.045$ & 4 & 20 & 0.0544 (0.06) & 0.0815 (0.09) & 0.563 [0.5, 0.75] & 3/20 & 0.0028 & 0.028 & $-0.76$ \\
DFT@100 (12), $s=0.045$ & DFT@100, $s=0.045$ & 5 & 20 & 0.0453 (0.05) & 0.0815 (0.09) & 0.503 [0.333, 0.667] & 1/20 & $2.4\times10^{-4}$ & 0.0042 & $-0.94$ \\
\midrule
DFT@100 (12), $s=1$ & DFT@100, $s=1$ & 1 & 20 & 0.118 (0.13) & 1.18 (1.3) & 0.126 [0.0588, 0.246] & 2/20 & $9.5\times10^{-6}$ & $2.6\times10^{-4}$ & $-0.97$ \\
DFT@100 (12), $s=1$ & DFT@100, $s=1$ & 2 & 20 & 0.0906 (0.1) & 0.838 (0.925) & 0.109 [0.0606, 0.15] & 0/20 & $1.9\times10^{-6}$ & $7.6\times10^{-5}$ & $-1.00$ \\
DFT@100 (12), $s=1$ & DFT@100, $s=1$ & 3 & 20 & 0.0906 (0.1) & 0.661 (0.73) & 0.15 [0.0833, 0.286] & 1/20 & $1.3\times10^{-4}$ & 0.0025 & $-0.98$ \\
DFT@100 (12), $s=1$ & DFT@100, $s=1$ & 4 & 20 & 0.077 (0.085) & 0.643 (0.71) & 0.125 [0.0779, 0.242] & 1/20 & $3.8\times10^{-6}$ & $1.1\times10^{-4}$ & $-0.99$ \\
DFT@100 (12), $s=1$ & DFT@100, $s=1$ & 5 & 20 & 0.104 (0.115) & 0.634 (0.7) & 0.159 [0.122, 0.305] & 0/20 & $1.9\times10^{-6}$ & $7.6\times10^{-5}$ & $-1.00$ \\
\midrule
DFT@100 (12s), $s=0.045$ & DFT@100, $s=0.045$ & 1 & 20 & 0.0362 (0.04) & 0.0997 (0.11) & 0.406 [0.312, 0.556] & 0/20 & $9.5\times10^{-5}$ & 0.002 & $-1.00$ \\
DFT@100 (12s), $s=0.045$ & DFT@100, $s=0.045$ & 2 & 20 & 0.0362 (0.04) & 0.077 (0.085) & 0.414 [0.308, 0.556] & 3/20 & $3.6\times10^{-4}$ & 0.0058 & $-0.91$ \\
DFT@100 (12s), $s=0.045$ & DFT@100, $s=0.045$ & 3 & 20 & 0.0408 (0.045) & 0.0725 (0.08) & 0.522 [0.4, 0.833] & 3/20 & 0.0012 & 0.015 & $-0.82$ \\
DFT@100 (12s), $s=0.045$ & DFT@100, $s=0.045$ & 4 & 20 & 0.0453 (0.05) & 0.0815 (0.09) & 0.577 [0.4, 0.875] & 4/20 & 0.0094 & 0.067 & $-0.66$ \\
DFT@100 (12s), $s=0.045$ & DFT@100, $s=0.045$ & 5 & 20 & 0.0362 (0.04) & 0.0815 (0.09) & 0.414 [0.3, 0.8] & 2/20 & 0.0011 & 0.014 & $-0.83$ \\
\midrule
DFT@100 (12s), $s=1$ & DFT@100, $s=1$ & 1 & 20 & 0.0362 (0.04) & 1.18 (1.3) & 0.0326 [0.0153, 0.0649] & 0/20 & $1.9\times10^{-6}$ & $7.6\times10^{-5}$ & $-1.00$ \\
DFT@100 (12s), $s=1$ & DFT@100, $s=1$ & 2 & 20 & 0.0408 (0.045) & 0.838 (0.925) & 0.0463 [0.0349, 0.0526] & 0/20 & $8.8\times10^{-5}$ & 0.002 & $-1.00$ \\
DFT@100 (12s), $s=1$ & DFT@100, $s=1$ & 3 & 20 & 0.0362 (0.04) & 0.661 (0.73) & 0.0503 [0.0296, 0.125] & 0/20 & $1.9\times10^{-6}$ & $7.6\times10^{-5}$ & $-1.00$ \\
DFT@100 (12s), $s=1$ & DFT@100, $s=1$ & 4 & 20 & 0.0317 (0.035) & 0.643 (0.71) & 0.0611 [0.0294, 0.0909] & 0/20 & $8.8\times10^{-5}$ & 0.002 & $-1.00$ \\
DFT@100 (12s), $s=1$ & DFT@100, $s=1$ & 5 & 20 & 0.0362 (0.04) & 0.634 (0.7) & 0.0736 [0.0519, 0.108] & 0/20 & $1.9\times10^{-6}$ & $7.6\times10^{-5}$ & $-1.00$ \\
\midrule
EV (12), $s=0.045$ & EV, $s=0.045$ & 1 & 20 & 0.272 (0.3) & 0.566 (0.625) & 0.479 [0.308, 0.667] & 1/20 & $8.2\times10^{-5}$ & 0.002 & $-0.90$ \\
EV (12), $s=0.045$ & EV, $s=0.045$ & 2 & 20 & 0.512 (0.565) & 2.75 (3.04) & 0.269 [0.137, 0.351] & 0/20 & $1.9\times10^{-6}$ & $7.6\times10^{-5}$ & $-1.00$ \\
EV (12), $s=0.045$ & EV, $s=0.045$ & 3 & 20 & 1.44 (1.58) & 4.14 (4.57) & 0.417 [0.213, 0.549] & 1/20 & $9.5\times10^{-6}$ & $2.6\times10^{-4}$ & $-0.97$ \\
EV (12), $s=0.045$ & EV, $s=0.045$ & 4 & 20 & 0.938 (1.03) & 3.88 (4.29) & 0.243 [0.116, 0.397] & 0/20 & $1.9\times10^{-6}$ & $7.6\times10^{-5}$ & $-1.00$ \\
EV (12), $s=0.045$ & EV, $s=0.045$ & 5 & 20 & 0.467 (0.515) & 3.65 (4.03) & 0.113 [0.0541, 0.396] & 1/20 & $3.8\times10^{-6}$ & $1.1\times10^{-4}$ & $-0.99$ \\
\midrule
EV (12), $s=1$ & EV, $s=1$ & 1 & 20 & 0.0453 (0.05) & 0.0544 (0.06) & 0.794 [0.5, 1.2] & 6/20 & 0.082 & 0.49 & $-0.44$ \\
EV (12), $s=1$ & EV, $s=1$ & 2 & 20 & 0.0227 (0.025) & 0.0362 (0.04) & 0.707 [0.5, 1] & 2/20 & 0.0083 & 0.067 & $-0.67$ \\
EV (12), $s=1$ & EV, $s=1$ & 3 & 20 & 0.0181 (0.02) & 0.0272 (0.03) & 1 [0.5, 1.2] & 6/20 & 0.31 & 0.94 & $-0.26$ \\
EV (12), $s=1$ & EV, $s=1$ & 4 & 20 & 0.0272 (0.03) & 0.0181 (0.02) & 1 [0.5, 2] & 8/20 & 0.87 & 0.94 & $+0.04$ \\
EV (12), $s=1$ & EV, $s=1$ & 5 & 20 & 0.0181 (0.02) & 0.0272 (0.03) & 0.775 [0.333, 1] & 5/20 & 0.082 & 0.49 & $-0.44$ \\
\midrule
EV (12s), $s=0.045$ & EV, $s=0.045$ & 1 & 20 & 0.0997 (0.11) & 0.566 (0.625) & 0.161 [0.0769, 0.367] & 2/20 & $1.9\times10^{-5}$ & $4.8\times10^{-4}$ & $-0.95$ \\
EV (12s), $s=0.045$ & EV, $s=0.045$ & 2 & 20 & 0.0861 (0.095) & 2.75 (3.04) & 0.0422 [0.019, 0.118] & 0/20 & $1.9\times10^{-6}$ & $7.6\times10^{-5}$ & $-1.00$ \\
EV (12s), $s=0.045$ & EV, $s=0.045$ & 3 & 20 & 0.172 (0.19) & 4.14 (4.57) & 0.0453 [0.036, 0.0525] & 0/20 & $1.9\times10^{-6}$ & $7.6\times10^{-5}$ & $-1.00$ \\
EV (12s), $s=0.045$ & EV, $s=0.045$ & 4 & 20 & 0.113 (0.125) & 3.88 (4.29) & 0.0316 [0.0174, 0.0368] & 0/20 & $1.9\times10^{-6}$ & $7.6\times10^{-5}$ & $-1.00$ \\
EV (12s), $s=0.045$ & EV, $s=0.045$ & 5 & 20 & 0.109 (0.12) & 3.65 (4.03) & 0.0279 [0.0144, 0.0536] & 0/20 & $1.9\times10^{-6}$ & $7.6\times10^{-5}$ & $-1.00$ \\
\midrule
EV (12s), $s=1$ & EV, $s=1$ & 1 & 20 & 0.0181 (0.02) & 0.0544 (0.06) & 0.365 [0.2, 0.6] & 2/20 & $2.5\times10^{-4}$ & 0.0043 & $-0.93$ \\
EV (12s), $s=1$ & EV, $s=1$ & 2 & 20 & 0.0181 (0.02) & 0.0362 (0.04) & 0.5 [0.5, 0.8] & 2/20 & 0.0032 & 0.029 & $-0.75$ \\
EV (12s), $s=1$ & EV, $s=1$ & 3 & 20 & 0.0181 (0.02) & 0.0272 (0.03) & 0.816 [0.4, 1] & 5/20 & 0.11 & 0.49 & $-0.41$ \\
EV (12s), $s=1$ & EV, $s=1$ & 4 & 20 & 0.0181 (0.02) & 0.0181 (0.02) & 1 [0.333, 2] & 7/20 & 0.44 & 0.94 & $-0.20$ \\
EV (12s), $s=1$ & EV, $s=1$ & 5 & 20 & 0.0136 (0.015) & 0.0272 (0.03) & 0.5 [0.286, 0.75] & 3/20 & 0.0025 & 0.028 & $-0.77$ \\
\bottomrule
\end{tabular}
\end{adjustbox}
\end{table*}

Table~\ref{tab:cc6-si-dft2} gives \DFTtwo{N} against \DFT{N} at the same $N$ and $s = 1$.
\begin{table*}
\centering\footnotesize
\setlength{\tabcolsep}{4pt}
\caption{DFT2 vs DFT at the same $N$, $s=1$ (S4). Fold $=10^{\mathrm{median}\,\Delta}$, $\Delta=\log_{10}$VPT$_{\rm arm}-\log_{10}$VPT$_{\rm ref}$ (VPT $=0$ floored at $dt/2$); fold $>1$ = arm better. Per-layer CI: order statistics ($n=20$, coverage 95.9\%); pooled: seed-cluster bootstrap, $p$ overstated (pseudo-replicated) and not Holm-adjusted. $p$: two-sided Wilcoxon signed-rank (zsplit); $p_{\rm Holm}$ within family SI-dft2.}
\label{tab:cc6-si-dft2}
\begin{adjustbox}{max width=\textwidth}
\begin{tabular}{llcrrrrrrrr}
\toprule
Arm & Reference & $L$ & $n$ & Med.\ arm, $\lambda$ (t.u.) & Med.\ ref., $\lambda$ (t.u.) & Fold [95\% CI] & Wins & $p$ & $p_{\rm Holm}$ & $r_{\rm rb}$ \\
\midrule
DFT2@1000, $s=1$ & DFT@1000, $s=1$ & 1 & 20 & 0.557 (0.615) & 2.12 (2.34) & 0.174 [0.108, 0.392] & 1/20 & $5.7\times10^{-6}$ & $2.9\times10^{-5}$ & $-0.98$ \\
DFT2@1000, $s=1$ & DFT@1000, $s=1$ & 2 & 20 & 0.186 (0.205) & 1.33 (1.46) & 0.162 [0.0968, 0.241] & 0/20 & $1.9\times10^{-6}$ & $2.9\times10^{-5}$ & $-1.00$ \\
DFT2@1000, $s=1$ & DFT@1000, $s=1$ & 3 & 20 & 0.131 (0.145) & 1.25 (1.39) & 0.157 [0.0678, 0.241] & 0/20 & $1.9\times10^{-6}$ & $2.9\times10^{-5}$ & $-1.00$ \\
DFT2@1000, $s=1$ & DFT@1000, $s=1$ & 4 & 20 & 0.0951 (0.105) & 1.16 (1.27) & 0.0917 [0.053, 0.146] & 0/20 & $1.9\times10^{-6}$ & $2.9\times10^{-5}$ & $-1.00$ \\
DFT2@1000, $s=1$ & DFT@1000, $s=1$ & 5 & 20 & 0.0725 (0.08) & 0.734 (0.81) & 0.105 [0.0469, 0.149] & 0/20 & $1.9\times10^{-6}$ & $2.9\times10^{-5}$ & $-1.00$ \\
\midrule
DFT2@100, $s=1$ & DFT@100, $s=1$ & 1 & 20 & 0.145 (0.16) & 1.18 (1.3) & 0.18 [0.0698, 0.256] & 0/20 & $1.9\times10^{-6}$ & $2.9\times10^{-5}$ & $-1.00$ \\
DFT2@100, $s=1$ & DFT@100, $s=1$ & 2 & 20 & 0.113 (0.125) & 0.838 (0.925) & 0.149 [0.0851, 0.206] & 0/20 & $1.9\times10^{-6}$ & $2.9\times10^{-5}$ & $-1.00$ \\
DFT2@100, $s=1$ & DFT@100, $s=1$ & 3 & 20 & 0.0906 (0.1) & 0.661 (0.73) & 0.19 [0.0833, 0.391] & 0/20 & $1.9\times10^{-6}$ & $2.9\times10^{-5}$ & $-1.00$ \\
DFT2@100, $s=1$ & DFT@100, $s=1$ & 4 & 20 & 0.0815 (0.09) & 0.643 (0.71) & 0.123 [0.0811, 0.203] & 0/20 & $8.8\times10^{-5}$ & $1.8\times10^{-4}$ & $-1.00$ \\
DFT2@100, $s=1$ & DFT@100, $s=1$ & 5 & 20 & 0.0589 (0.065) & 0.634 (0.7) & 0.0999 [0.0567, 0.216] & 0/20 & $1.9\times10^{-6}$ & $2.9\times10^{-5}$ & $-1.00$ \\
\midrule
DFT2@60, $s=1$ & DFT@60, $s=1$ & 1 & 20 & 0.0951 (0.105) & 0.666 (0.735) & 0.162 [0.0982, 0.354] & 1/20 & $3.8\times10^{-6}$ & $2.9\times10^{-5}$ & $-0.99$ \\
DFT2@60, $s=1$ & DFT@60, $s=1$ & 2 & 20 & 0.113 (0.125) & 0.639 (0.705) & 0.163 [0.107, 0.273] & 1/20 & $3.8\times10^{-6}$ & $2.9\times10^{-5}$ & $-0.99$ \\
DFT2@60, $s=1$ & DFT@60, $s=1$ & 3 & 20 & 0.0815 (0.09) & 0.553 (0.61) & 0.158 [0.122, 0.229] & 2/20 & $2.0\times10^{-4}$ & $2.0\times10^{-4}$ & $-0.95$ \\
DFT2@60, $s=1$ & DFT@60, $s=1$ & 4 & 20 & 0.0634 (0.07) & 0.566 (0.625) & 0.125 [0.0959, 0.244] & 0/20 & $1.9\times10^{-6}$ & $2.9\times10^{-5}$ & $-1.00$ \\
DFT2@60, $s=1$ & DFT@60, $s=1$ & 5 & 20 & 0.0634 (0.07) & 0.394 (0.435) & 0.167 [0.103, 0.242] & 0/20 & $1.9\times10^{-6}$ & $2.9\times10^{-5}$ & $-1.00$ \\
\bottomrule
\end{tabular}
\end{adjustbox}
\end{table*}

\section{Simulation settings and reproducibility}
\label{sec:S-implementation}

\paragraph{Register geometry.}
Atoms occupy the fixed layout: a square lattice with a nominal pitch of $6\,\mu$m, four sites wide, with a small random displacement applied to every site, which breaks the regular lattice symmetry; a run uses the first $n$ sites, the 8-qubit register of the main text is the bottom $4\times2$ block [main-text Fig.~1(a)], and the exploratory 12- and 16-qubit registers of Sec.~\ref{sec:S-controls} are the bottom $4\times3$ and $4\times4$ blocks, with the 8-in-12 and 8-in-16 controls reading qubits $\{1,2,4,5,6,7,9,10\}$ and $\{0,3,5,6,9,10,12,15\}$.
The mean nearest-neighbor distance of the eight sites is $\bar R = 5.8\,\mu$m, and positions are fixed throughout a run.

\paragraph{Device constants.}
The Lorenz and double-scroll sweep simulations, using QuTiP and emu-sv, were built on Pulser's \texttt{DigitalAnalogDevice}, whose interaction coefficient is $C_6/\hbar = 5.42\e{6}$ rad\,$\mu$m$^6$/$\mu$s (Rydberg level 70); at $\bar R = 5.8\,\mu$m the nearest-neighbor interaction $C_6/\bar R^6 \approx 1.4\e{2}$ rad/$\mu$s exceeds the largest drive $P_\Omega = 10$ rad/$\mu$s by an order of magnitude.
The hardware run of main-text Sec.~III\,C (Sec.~\ref{sec:S-hardware}) and its matched emulator instead use the specifications of the Fresnel device, $C_6/\hbar = 8.66\e{5}$ rad\,$\mu$m$^6$/$\mu$s (Rydberg level 60).

\paragraph{Normalization conventions.}
For the production Lorenz trajectory the max-abs divisor of main-text Eq.~(2) is $46.1205$ (the two integrations of the reproducibility paragraph below give $46.12052738469245$ and $46.120527371514335$).
An earlier convention divided the series by the Frobenius norm of the training window, $\|d\|_F = 1094.07$; it is the max-abs formula with $s_F = 46.1205/1094.07 = 0.042$. Runs made under it (the hyperparameter sweeps of Sec.~\ref{sec:S-sweeps} and the 12- and 16-qubit \EV\ runs of Sec.~\ref{sec:S-controls}) are labeled Frobenius and carry $s_F = 0.042$; they are not labeled $s = 0.045$.

\paragraph{Random matrices and seeds.}
Every random matrix ($W^{(l)}_{\mathrm{DE}}$, $W_u$, $W_r$, $W_M$ and the $84\times8$ matrix $A$ of the \msub{1r} subset) has entries drawn uniformly from $[-1, 1]$ and is divided by its largest singular value, then multiplied by the target $\rho$ ($0.9$ for $W_{\mathrm{DE}}$, $W_u$ and $W_r$; $\rhoM = 15$); this convention holds for square and non-square matrices alike.
The seed determines these matrices (the constructors reseed the NumPy generator, so the matrices depend only on the seed) and the shot sampling; the Lorenz initial condition is the same for every run, and the 20 production seeds are listed in the sweep specifications.
The closed-loop forecast of main-text Fig.~2(a) starts at $(x, y, z) = (-5.09, -7.33, 23.71)$.

\paragraph{Pulse-parameter encoding.}
The three encoded scalars $(y_\Omega, y_\delta, y_\phi) = W^{\mathrm{DE}} u_t$ are mapped to pulse parameters as
\begin{equation}
\Omega = P_\Omega\,\min\!\big(|y_\Omega| + \Omega_0,\,1\big),\qquad
\delta = P_\delta\,\mathrm{clip}(y_\delta, -1, 1),\qquad
\phi = y_\phi,
\label{eq:S-fde}
\end{equation}
with $P_\Omega = P_\delta = 10$ rad/$\mu$s and the normalized Rabi offset $\Omega_0 = 0.5654866776461628$. The Rabi channel uses the absolute value of its input plus this offset, so $\Omega$ never falls below 5.65 rad/$\mu$s and the encoding is even in $y_\Omega$.
Every parameter is clipped to $[-1, 1]$ before the ceiling is applied, except $\phi$, so the phase is unclipped and in radians; for a single global pulse applied to the initial state, changing this phase does not affect the final $Z$-basis probabilities.
The $1 \times 3$ encoding matrices are rescaled to largest singular value 0.9, which bounds $|y| \le 0.9\,\|u_t\|_2$; on the Lorenz training window $\max_t \|u_t\|_2 \approx 1.09\,s$, so the $\delta$ clip is inactive during training and the $\Omega$ clip is active whenever $|y_\Omega| > 1 - \Omega_0 = 0.435$; in closed-loop prediction further clipping can occur, and no clip events are logged.
The double scroll uses the per-step $\ell_2$ normalization of Eq.~(\ref{eq:S-norm-l2}) for the reason given in Sec.~\ref{sec:S-doublescroll}; the run script selects $\ell_2$ for the double scroll and Frobenius or max-abs for Lorenz, always on the training window only.

\paragraph{VPT horizon and boundary cases.}
The valid prediction time uses $\varsigma_i$ computed from the ground-truth segment being evaluated and returns $dt$ times the first index at which $a(t) > \theta$.
The nominal horizon is 300 steps; if $a(t)$ has not crossed $\theta$ by then, the forecast is extended until the first crossing, capped at $\Ttrain = 1530$ steps, and no in-scope run reaches the cap.
The implementation uses \texttt{np.argmax(a > threshold)}, which returns 0 both when the first element exceeds the threshold and when none does, with a guard for the second case.
Checks of all 8590 in-scope runs confirm that the guard handles both cases correctly. The 13 runs with $a(0) > \theta$ are stored as $\VPT = 0$, and every stored VPT equals the one recomputed with the production metric and with an independent first-crossing implementation; in 12 extended runs the extension stopped early because $\varsigma_i$ is recomputed on the longer window, and they are flagged in the ledger.

\paragraph{Lyapunov exponents.}
Both $\lmax$ values were recomputed with the QR method of Sec.~\ref{sec:S-doublescroll} on the production vector fields: Lorenz-63 gives $0.9076 \pm 0.0035$, and the conventional 0.906 is used throughout (one Lyapunov time $= 1.104$ time units $= 110$ steps at $dt = 0.01$); the double scroll gives $0.09150 \pm 0.00036$, which replaces the earlier 0.0908.

\paragraph{Backends and software.}
The 8-qubit simulations used QuTiP~\cite{johansson2013qutip} through the Pulser~\cite{silverio2022pulser} sequence builder; the 12- and 16-qubit register-size runs used the emu-sv state-vector emulator.
Sampled feature maps draw their $N$ shots from the emulated final state.
The analysis environment is CPython 3.11.10 with numpy 2.4.5, scipy 1.17.1, qutip 5.2.3, pulser 1.8.0, emu-sv 2.7.7 and torch 2.10.0; notebooks run with papermill 2.7.0 in the project's Poetry environment.

\section{Hardware implementation and verification}
\label{sec:S-hardware}

Main-text Sec.~III\,C reports the run of \DFT{60} ($s = 1$, $L = 1$, seed 1569) on the Fresnel processor FRESNEL\_CAN1 with its matched emulator.
Main-text Fig.~3(a) shows the same run over its whole training window; this section specifies the configuration, verification procedures, and shot accounting.

\paragraph{Configuration.}
The 8-atom production layout was replicated at six centers within a 48-atom array. The replicas are treated as independent registers. Each job returns one 48-bit string per physical shot; partitioning it into six 8-bit strings supplies the logical measurement records. Thus 10 physical shots per job provide 60 logical shots per time step, matching the shot count of the \DFT{60} sweeps.
The model is the production one ($n = 8$, $L = 1$, $\alpha = 0.4$, $\rhoM = 15$, $\eta = 10^{-8}$) with the 1530-step training window (150 warm-up steps) and a nominal forecast horizon of 200 steps extended to the first threshold crossing; the forecast ran 256 steps, so its error crossed $\theta$ inside the window.
Both training and closed-loop forecasting were executed on the hardware through the cloud backend; the count dictionary of every step was stored, together with the per-step measurement vector, reservoir state and generator state of the prediction phase, making this the only run in the study with stored prediction-phase features.
The device constants of the hardware and of the two matched emulators are given in Sec.~\ref{sec:S-implementation}.

\paragraph{Matched emulators and seed selection.}
Seed 1569 was selected for the hardware run as the seed with the largest VPT among the 20 seeds of the \DFT{60}, $s = 1$, $L = 1$ cell of the emulator sweep (4.27 Lyapunov times; runner-up 1.25; cell median 0.67). The hardware result therefore characterizes a selected instance relative to its matched emulator, rather than typical emulator performance.
The selected sweep instance uses Pulser's \texttt{DigitalAnalogDevice}, whose interaction coefficient is 6.3 times Fresnel's.
A second matched simulation was therefore performed with the FRESNEL\_CAN1 specifications fetched on the day of the analysis (one register, 60 sampled shots, no hardware noise, count dictionaries saved); it forecasts 3.61 Lyapunov times and is the emulator shown in main-text Fig.~3.
The hardware VPT of 2.31 Lyapunov times is 0.64 of the Fresnel-constant twin and 0.54 of the sweep member; both ratios are descriptive ($n = 1$). The rank of seed 1569 under Fresnel's constants is unknown because no other seed was evaluated with those constants.

\paragraph{Verification.}
Training pulses depend only on the input data, so the QPU and both emulators use identical control sequences, although their device specifications differ: the pulse parameters of all 1530 training steps are identical (maximum difference 0), and the emulators share the QPU run's reservoir matrices.
The DFT features of every training and prediction step were rebuilt from the stored QPU count dictionaries through the production feature map (prediction steps with the stored per-step generator state) and reproduce the stored measurement vectors to $2.8\e{-17}$; the closed-loop forecast replayed from the stored features reproduces the stored forecast to $2.2\e{-9}$, and the reservoir recursion reproduces the stored training states to $2.3\e{-9}$.
The stored VPT of each run is reproduced by the metric code on the stored arrays.
For the Fresnel-matched emulator, the features cannot be reconstructed exactly from its count dictionaries (maximum difference $2.4\e{-4}$), because the local sampler draws from the global generator before the DFT orderings and that state is not stored; this residual is reported as a reconstruction limitation rather than an exact-replay verification.

\paragraph{Shot accounting.}
The run used 1786 jobs, one per training and prediction step, and 17,863 physical shots (107,178 logical shots): every job requested 10 shots, and three training steps returned 11 shots, which were kept as delivered.

\paragraph{Training phase.}
Main-text Fig.~3(a) shows that the training window includes transitions between the two wings of the Lorenz attractor: within the training window $x$ changes sign 6 times after the warm-up (7 in all), each a switch between the two wings of the attractor, whereas both forecast windows lie on a single wing, with the first sign change 6.60 Lyapunov times after the forecast start, beyond either horizon.
The one-step training fit of the QPU read-out, $\Wout$ applied to the states rebuilt from the raw counts, has a normalized error of 0.0025 over the ridge window (root mean square of $a(t)$ of main-text Eq.~(14)).
\section{DFT approximation and feature-map controls}
\label{sec:S-closedform}

\begin{figure}
\centering
\includegraphics{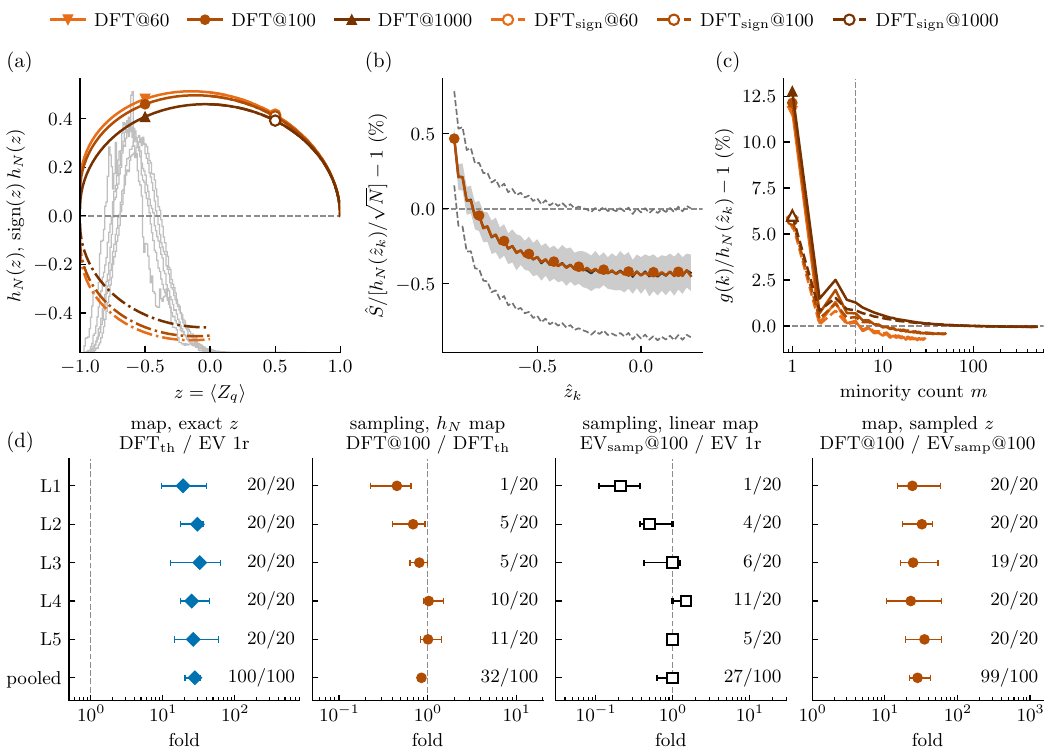}
\caption{The DFT feature is approximated by a nonlinear map of the one-body magnetization that is even to leading order. Controlled comparisons identify the feature map as the main source of the improvement at $s = 1$.
(a) $\hN(z)$ (solid) and $\mathrm{sign}(z)\,\hN(z)$ (dash-dot) for $N$ = 60, 100, 1000; grey: distribution of the operating $z$ at $s = 1$, $L = 1$ to 5.
(b) Stored \DFT{100} traces against the closed form evaluated at their own counts, binned by $k$ (bins with $m \ge 5$ and at least 20 values; for $m < 5$ see c): bin means (orange), the pipeline map $g(k)$ (dark line), and the $\pm 2\sigma$ single-value band around $g(k)$ with the measured ordering constant (grey) or with 0.328 (dashed).
Fractions of stored values ($m \ge 5$) within $2\sigma$ of the closed form at their own counts $\hat z_k$ (ordering noise only; not the comparison with the exact $z$ of the EV twin): 9.0\,\% with the measured band, 84.9\,\% with the 0.328 band; within $2\sigma$ (measured) of $g(k)$: 94.9\,\%.
The line $g(k)/\hN - 1$ shows the deterministic difference between the pipeline and the analytical approximation.
(c) Relative residual of the pipeline map against the minority count $m$ (filled: minority 1; open: minority 0); the residual is not determined by $m$ alone across the tested $N$ values.
(d) Paired $\VPT$ folds at $s = 1$, $N = 100$, per layer and pooled (95\,\% order-statistic CI; pooled: seed-cluster bootstrap, pseudo-replicated); numbers are wins/$n$.
Pooled: \DFTth/\EV{} \msub{1r} 28.1 [20.4, 33.1], \DFT{100}/\DFTth{} 0.85 [0.77, 0.91], \EVsamp{100}/\EV{} \msub{1r} 1.00 [0.63, 1.00], \DFT{100}/\EVsamp{100} 28.2 [22.0, 42.9].
The \EVsamp{100}/\EV{} \msub{1r} cost is measurable only at $L = 1$ (0.21); beyond $L = 1$ both linear arms are at the floor.
$N = 60$ and 1000: Sec.~\ref{sec:S-statistics}. $n = 20$ seeds per layer.}
\label{fig:S-closedform}
\end{figure}

The DFT feature map transforms the measurement record into one feature per qubit.
For each qubit $q$ the $N$ measured bits of a time step are placed in a random order and Fourier transformed along the shot axis; the feature $\Shat_q$ is the mean modulus over all $N$ bins, including the zero-frequency bin, averaged over $R = 1000$ orderings [main-text Eq.~(8)].
The two- and three-body entries of the 92-dimensional vector are means of the one-body values [main-text Eq.~(9)].
Under independent Bernoulli sampling, the nonzero-frequency spectrum reflects fluctuations about the mean. The feature $\Shat_q$ combines their magnitudes with a zero-frequency contribution. Conditional on the measured count, the complete permutation average yields a deterministic function of that count; it does not require the permuted positions to be independent.
Its expectation is approximated by main-text Eq.~(10), $\hN(z_q)/\sqrt N$, whose leading term is even in the magnetization. The sign dependence enters through the zero-frequency contribution, which is $O(1/\sqrt N)$ in $\hN$ and $O(1/N)$ in $\Shat_q$ [Fig.~\ref{fig:S-closedform}(a)].

\paragraph{Verification on stored traces.}
In this section, $k$ denotes the number of ones in a single-atom record, so $\hat z_k=1-2k/N$ and the observed minority count is $m=\min(k,N-k)$.
On the stored \DFT{100} traces at $s = 1$ (100 runs, $\hat z$ recovered from the \DFTclosed{} twin), $R^2 = 0.999$ against $\hN(\hat z)/\sqrt N$ [Fig.~\ref{fig:S-closedform}(b)].
When evaluated on synthetic single-qubit counts, the production pipeline differs from the analytical approximation by at most 0.78\,\%, 0.68\,\% and 1.27\,\% at $N$ = 60, 100 and 1000 wherever the minority count obeys $m = N(1 - |z|)/2 \ge 5$ [Sec.~\ref{sec:S-dftderivation}]; below $m = 5$ the finite-$N$ corrections grow [Fig.~\ref{fig:S-closedform}(c)].
At $N = 100$ the pipeline map $g(k)$ carries a deterministic offset $g(k)/\hN - 1$ of $-0.1\,\%$ to $-0.3\,\%$ over the operating range of $z$ ($-0.45\,\%$ near $z = 0$), larger than the residual ordering noise; panel (b) is therefore drawn against $g(k)$.
The 92-dimensional feature vector is generated by only $n = 8$ one-body features: the numerical rank of every \DFTth{} training matrix is 8 (median and maximum over 100 runs), as it is for the one-body EV subset \msub{1r}.
The analytical approximation also allows the feature to be evaluated without a Fourier transform: \DFTclosed{}, which applies $\hN$ to the sampled $\hat z_q$, gives a pooled fold of 1.00 [0.97, 1.06] over \DFT{100} (no difference established; the pooled CI lies within $\pm 6\,\%$), and equivalence within the margin [0.8, 1.25] is formally shown at $L = 2$ (90\,\% CI [0.88, 1.16]).

\paragraph{Feature-map and sampling contributions.}
Figure~\ref{fig:S-closedform}(d) separates the effect of the feature map from the effect of estimating its inputs.
All four variants use the same eight one-body observables at $s = 1$ and $N = 100$; they differ in whether the map is linear (\EV{} \msub{1r}, \EVsamp{100}) or $\hN$ (\DFTth, \DFT{100}), and in whether $z$ is exact or sampled.
\DFTth{} is the closed form evaluated on the exact magnetization at the $N = 100$ scale.
On exact $z$, replacing the linear map by $\hN$ gives a pooled median paired $\VPT$ fold of 28.1 [20.4, 33.1], with 100/100 wins and 20/20 in every layer; the per-layer folds are 19, 30, 33, 25 and 27 for $L = 1$ to 5.
Using 100 sampled shots with $\hN$ gives a fold of 0.85 [0.77, 0.91] pooled; the reduction is concentrated at $L = 1$, where \DFT{100}/\DFTth{} is 0.45 [0.23, 0.65] (1/20 wins), and is not established from $L = 4$ on (folds 1.03 and 1.01 at $L = 4$ and 5, CIs containing 1).
Sampling the linear feature map, \EVsamp{100}/\EV{} \msub{1r}, is 1.00 [0.63, 1.00] pooled; this cost is measurable only at $L = 1$ (0.21 [0.11, 0.38]), because beyond $L = 1$ both linear arms are at the floor.
At equal shots, \DFT{100}/\EVsamp{100} is 28.2 [22.0, 42.9] pooled with 99/100 wins.
These controls attribute the improvement at strong encoding amplitude to the nonlinear feature map $\hN$, rather than to increased measurement information.
Only $\hN$ was tested; other nonlinear transformations of the exact one-body expectation values were not evaluated. The result is therefore specific to this map and operating regime. Its dynamical mechanism remains unresolved, as discussed in the main text.
The map discards the sign of $z$ except through the zero-frequency term; variants that restore the sign from the sampled bits, or that use the exact sign, are compared in Sec.~\ref{sec:S-variants}.

\section{Model variants and hyperparameters}
\label{sec:S-versions}

This section specifies the model variants and shared hyperparameters used in the numerical comparisons.

\paragraph{Model variants.}
The variants differ in the construction of the measurement vector $M_t$ or in the removal of an input channel from the classical reservoir (Table~\ref{tab:S-versions}).
Unless otherwise indicated, each configuration uses the same 20 seeds at depths $L=1,\ldots,5$.
Comparisons are paired by seed and depth and, where applicable, by encoding amplitude $s$ and shot count $N$.
A seed fixes the encoding and reservoir matrices and the pseudorandom sampling sequence (Sec.~\ref{sec:S-implementation}); all runs use the same Lorenz trajectory.
The \EV\ reference uses exact expectation values of the main-text EV feature vector.
EV + noise is a simulator-only perturbation of that reference at eight noise amplitudes $\sigma$, evaluated at $L=1$ (Sec.~\ref{sec:S-surrogate}).
\DFT{$N$} uses $N$ sampled shots and $R=1000$ random orderings.
The \classarm\ control sets $W_M=0$, removing the quantum input channel from the classical recurrence.
The \qdrive\ control sets $W_u=0$; the direct term $\tanh u_t$ remains in the read-out state, so this control does not remove all direct classical input dependence.

\begin{table}[h]
\caption{Model variants. Unless indicated otherwise, each configuration uses $L=1,\ldots,5$ and 20 seeds. $N$ is the number of sampled shots per time step; $\Nt$ denotes the nominal count assigned to the simulation surrogate.}
\label{tab:S-versions}
\footnotesize
\begin{ruledtabular}
\begin{tabular}{llll}
Variant & Measurement vector or control & $s$ & Shot count \\
\hline
\EV & exact $Z$-string values; $d_M=92$ & $0.02$ to $1$ (six values) & exact \\
EV + noise & Eq.~\eqref{eq:S-evnoise}; eight $\sigma$; $L=1$ & $0.045$, $1$ & $\Nt=\sigma^{-2}$ \\
\DFT{$N$} & sampled DFT features; $R=1000$ & $0.02$ to $1$ (six values) & $60$, $100$, $1000$ \\
\classarm & $W_M=0$; exact EV otherwise & $0.045$, $1$ & exact \\
\qdrive & $W_u=0$; exact EV otherwise & $0.045$, $1$ & exact \\
\end{tabular}
\end{ruledtabular}
\end{table}

\paragraph{Hyperparameters.}
Table~\ref{tab:S-hyper} lists the shared hyperparameters and their selection procedures.
The exploratory sweeps are reported in Sec.~\ref{sec:S-sweeps}; matrix generation and input normalization are specified in Sec.~\ref{sec:S-implementation}.
Parameters selected for EV are retained for DFT without additional tuning.

\begin{table}[h]
\caption{Shared hyperparameters and selection procedures. $\rho(W)$ denotes the largest singular value.}
\label{tab:S-hyper}
\footnotesize
\begin{ruledtabular}
\begin{tabular}{lll}
Symbol & Value & Selection procedure \\
\hline
$\alpha$ & $0.4$ & sweep (inspection) \\
$\rhoM$ & $15$ & sweep (inspection) \\
$\Ttrain$ & $1530$ steps & sweep (inspection) \\
warm-up & $150$ steps & fixed \\
$\eta$ & $10^{-8}$ & fixed \\
$\rho(W_{\mathrm{DE}})$, $\rho(W_u)$, $\rho(W_r)$ & $0.9$ & fixed \\
$P_\Omega$, $P_\delta$ & $10$ rad/$\mu$s & fidelity maps \\
pulse, delay & $1000$ ns, $16$ ns & fixed \\
$N$ (DFT); $R$ & $60$, $100$, $1000$; $1000$ & design \\
$d_u$; $d_M=d_r$; $d_s$ & $3$; $92$; $96$ & $n=8$, one- to three-body entries \\
\end{tabular}
\end{ruledtabular}
\end{table}

\clearpage
\section{Derivation and interpretation of the DFT feature}
\label{sec:S-dftderivation}

\paragraph{Independent shots and Fourier magnitudes.}
For a fixed input and atom $q$, independent preparations and measurements give Bernoulli outcomes $b_j\in\{0,1\}$ with probability $p=(1-z)/2$ of outcome $1$, where $z=\langle Z_q\rangle$.
Suppressing the atom index, define
\begin{equation}
 F_k=\frac1N\sum_{j=0}^{N-1}b_j e^{2\pi i jk/N},
 \qquad S(b)=\frac1N\sum_{k=0}^{N-1}|F_k|.
 \label{eq:S-dft-definition}
\end{equation}
The index $k$ labels Fourier bins along the shot index, not frequencies of the physical evolution.
The zero-frequency term is exact: $F_0=\widehat p=N^{-1}\sum_jb_j$, so its contribution to $\mathbb E S$ is $p/N$.
For $k\ne0$, independence and the sum of the Fourier phases give
\begin{equation}
 \mathbb E F_k=0,\qquad
 \mathbb E|F_k|^2=\frac{p(1-p)}{N}.
\end{equation}
For generic nonzero bins, a central-limit approximation makes the real and imaginary parts independent, equal-variance Gaussian variables.
Their magnitude is therefore approximately Rayleigh distributed~\cite{fisher1929harmonic}, with
\begin{equation}
 \mathbb E|F_k|\simeq
 \frac{\sqrt\pi}{2}\sqrt{\frac{p(1-p)}{N}}
 =\frac{\sqrt\pi}{4}\frac{\sqrt{1-z^2}}{\sqrt N}.
\end{equation}
For even $N$, the Nyquist bin $k=N/2$ is real and instead has an approximately folded-normal magnitude.
Conjugate bins are also correlated; neither independence of all Fourier bins nor an exact Rayleigh law is assumed.

\paragraph{Leading approximation and finite-size corrections.}
Keeping the zero-frequency contribution exactly and the leading contribution from the nonzero bins yields the main-text closed-form approximation,
\begin{equation}
 \mathbb E S\simeq\frac{h_N(z)}{\sqrt N},\qquad
 h_N(z)=\frac{\sqrt\pi}{4}\sqrt{1-z^2}
       +\frac{1-z}{2\sqrt N}.
 \label{eq:S-dft-approximation}
\end{equation}
This expression neglects finite-$N$ corrections, including the exact fraction of nonzero bins, the exceptional real bin for even $N$, and deviations from the Gaussian approximation.
The relevant sampling scale near $p=0$ or $1$ is the expected minority count $m=N\min(p,1-p)$, rather than $N$ alone.

\paragraph{Conditioning on an observed record.}
The preceding calculation averages over independently sampled records.
After conditioning on an observed count $K=\sum_jb_j$, a random permutation instead produces exchangeable, correlated bits: with $\widehat p=K/N$,
\begin{equation}
 \operatorname{Cov}(b_i,b_j\mid K)
 =-\frac{\widehat p(1-\widehat p)}{N-1}\quad(i\ne j),
 \qquad
 \mathbb E_{\pi}|F_k|^2
 =\frac{\widehat p(1-\widehat p)}{N-1}\quad(k\ne0).
 \label{eq:S-dft-fixed-counts}
\end{equation}
Here $\mathbb E_{\pi}$ averages over permutations of the fixed record.
Consequently, the infinite-ordering average $G_N(\widehat p)=\mathbb E_{\pi}S$ is \emph{exactly} a function of the single-atom count, but
$G_N(\widehat p)\simeq h_N(\widehat z)/\sqrt N$, with $\widehat z=1-2\widehat p$, is only an approximation.
The observed minority count $\widehat m=\min(K,N-K)$ controls the corresponding near-boundary check.
For the tested values $N=60,100,1000$, the reported fixed-count checks agree with the implemented feature to within $1.3\%$ when $\widehat m\ge5$ (Sec.~\ref{sec:S-closedform}).
This is an empirical accuracy statement over those checks, not a uniform error bound.
This distinction separates the exact reduction to a nonlinear marginal feature from the approximate analytic formula used to describe it.

\paragraph{Symmetry, scale and endpoints.}
Complementing every bit leaves each nonzero Fourier magnitude unchanged and sends $F_0$ to $1-F_0$.
For corresponding orderings, and hence for their permutation averages, the exact identity is
\begin{equation}
 S(1-b)-S(b)=\frac{1-2\widehat p}{N}=\frac{\widehat z}{N}.
\end{equation}
Thus the leading term is even in $z$, while the zero-frequency term retains a smaller sign dependence.
The ratio of its coefficient to that of the even term in $h_N$ is $2/\sqrt{\pi N}$.
The maximum of the approximate map is at
\begin{equation}
 z_*=-\frac{2}{\sqrt{\pi N+4}}
     \simeq-\frac{2}{\sqrt{\pi N}},
\end{equation}
giving $z_*\simeq-0.144,-0.112,-0.036$ for $N=60,100,1000$.
At the deterministic endpoints the feature is exact: $S=1/N$ for $z=-1$ (all ones), and $S=0$ for $z=1$ (all zeros).
Correspondingly, $h_N(-1)=1/\sqrt N$ and $h_N(1)=0$.
Away from these endpoints, its leading scale is $N^{-1/2}$.

\paragraph{Finite ordering average.}
The implementation averages $S$ over $R$ independently generated permutations.
At fixed counts, the measured residual standard deviation is described by
\begin{equation}
 \operatorname{std}_{\pi}(\widehat S\mid K)
 \simeq c_{\mathrm{ord}}\,
       \frac{\sqrt{1-\widehat z^2}}{N\sqrt R}.
\end{equation}
The fitted constants are $c_{\mathrm{ord}}=0.095,0.093,0.095$ for $N=60,100,1000$, respectively.

These empirical constants describe permutation noise around the finite-count map $G_N$.
They do not include fluctuations between independently sampled measurement records or the deterministic discrepancy between $G_N$ and the closed-form approximation; the latter is assessed separately in Sec.~\ref{sec:S-closedform}.

\bibliography{refs}

\end{document}